\documentclass[10pt,letterpaper]{article}

\usepackage[T1]{fontenc}
\usepackage{times}
\usepackage[margin=1in]{geometry}
\usepackage{microtype}
\usepackage{amsmath,amssymb}
\usepackage{graphicx}
\usepackage[table]{xcolor}
\usepackage{array,booktabs,multirow,threeparttable}
\usepackage[font=small,labelfont=bf]{caption}
\usepackage{placeins}
\usepackage[numbers,sort&compress]{natbib}
\usepackage[hidelinks]{hyperref}
\usepackage{doi}

\DeclareGraphicsExtensions{.pdf,.png,.jpg,.jpeg}
\newcommand{\PaperTitle}{Structure as Code: Discovering Structural Design Strategies\texorpdfstring{\\}{ }with Large Language Models}
\hypersetup{
  pdftitle={\PaperTitle},
  pdfauthor={Zhengjie Liu, Zhiyuan Liu, Ruifeng Luo, Xianzhong Zhao}
}

\title{\PaperTitle}
\author{{\bfseries
    Zhengjie~Liu\textsuperscript{1,2},\enspace Zhiyuan~Liu\textsuperscript{1},\enspace
    Ruifeng~Luo\textsuperscript{3},\enspace Xianzhong~Zhao\textsuperscript{1,*}}\\[6pt]
  \textsuperscript{1}Tongji University\qquad
  \textsuperscript{2}Shanghai Innovation Institute\\[2pt]
  \textsuperscript{3}Arcplus ArcTron Data \& Innovation Technology Co., Ltd.
}
\date{}

\makeatletter
\renewcommand{\@maketitle}{\par
  \begingroup
    \centering
    \setlength{\parskip}{0pt}{\fontsize{16}{20}\selectfont\bfseries\@title\par}\vspace{16pt}{\normalsize\@author\par}\endgroup
  \vspace{22pt plus 2pt minus 2pt}}
\renewcommand{\section}{\@startsection{section}{1}{\z@}{-2ex plus -0.5ex minus -0.2ex}{1.5ex plus 0.3ex minus 0.2ex}{\large\bfseries\raggedright}}
\renewcommand{\subsection}{\@startsection{subsection}{2}{\z@}{-1.8ex plus -0.5ex minus -0.2ex}{0.8ex plus 0.2ex}{\normalsize\bfseries\raggedright}}
\renewcommand{\subsubsection}{\@startsection{subsubsection}{3}{\z@}{-1.5ex plus -0.5ex minus -0.2ex}{0.5ex plus 0.2ex}{\normalsize\bfseries\raggedright}}
\makeatother

\renewenvironment{abstract}{{\centering\large\bfseries\abstractname\par}\begin{quote}
}{\end{quote}\vspace{12pt}}

\begin{document}
\maketitle
\begingroup
\renewcommand{\thefootnote}{\fnsymbol{footnote}}
\footnotetext[1]{Corresponding author: Xianzhong Zhao
  (\href{mailto:x.zhao@tongji.edu.cn}{\nolinkurl{x.zhao@tongji.edu.cn}}).}
\endgroup

\begin{abstract}
Designing safe, serviceable structures that use materials efficiently involves repeated modeling and design checks that are time-consuming to perform manually.
Existing methods for generating and optimizing structures have different strengths. Engineers often need to tailor their strategies to the structural system, objectives, and constraints of each task.
We present \emph{StructCraft}, a framework for skeletal structures based on the idea of ``structure as code.'' An execution harness enables a large language model (LLM) to write design programs autonomously and refine its strategies using engineering feedback.
To make local changes easier when structural design operations are interdependent, we introduce an executable design graph that organizes composable code blocks by their data dependencies.
To identify effective combinations of changes within a limited structural analysis budget, we introduce a branching exploration mechanism guided by engineering feedback. It compares and recombines local improvements across branches, then checks the complete structure.
StructCraft found high-quality designs, outperforming the published winners on problems from six editions of the International Student Competition in Structural Optimization (ISCSO) and reducing mass by 2.2\% to 59.9\% relative to the lightest designs reported in the literature on 14 benchmarks.
Ablation studies showed that both mechanisms improved solution quality, and case studies illustrated how StructCraft autonomously developed novel structural configurations.

\par\smallskip
{\small\noindent\textbf{Keywords}\enspace
Intelligent design \(\cdot\) Large language models \(\cdot\) Code generation \(\cdot\)
Structural optimization\\[2pt]
\textbf{GitHub}\enspace
\href{https://github.com/liuzhengjie08/StructCraft}{\textcolor[HTML]{0057B8}{\texttt{https://github.com/liuzhengjie08/StructCraft}}}\par}
\end{abstract}

\section{Introduction}
\label{sec:introduction}

The design of building structures combines engineering judgment with structural mechanics to meet safety and serviceability requirements while using materials efficiently~\citep{liao2024generativereview}. Structural configuration, material choices, and member dimensions are coupled. Even a local change can affect the overall structural response, requiring repeated modeling, analysis, and design checks that take time and effort. The structural design also guides detailing, material procurement, and member fabrication, directly affecting construction costs.

The design of skeletal structures such as trusses, steel frames, and gridshells is a central problem in structural engineering. In these structures, node positions, member connectivity, and section sizes are closely coupled. Moving a node or changing member connectivity can redirect load paths and redistribute internal forces, requiring a fresh check of previously selected sections. Structural optimization typically represents node coordinates, member connectivity, and section sizes as continuous or discrete variables and searches the resulting design space. Ground-structure methods, for example, select members from a prescribed set of candidate connections, and mixed-integer formulations can incorporate buildability requirements into the layout search~\citep{fairclough2020layout}. Data-driven methods learn relationships between task conditions and structural designs from existing examples. Graph neural networks can predict member sizes for a given concrete frame layout, and conditional diffusion models can generate steel frame layouts~\citep{qin2025hgnn,li2025framediffusion}. These methods have different strengths, and their applicability depends on the parameterization, candidate set, or training data they use.

Structural design and optimization problems, however, vary considerably in their design variables, constraints, and objectives.
Some tasks require section selection for only a few groups of members, whereas others require a separate choice for each of several hundred members. Joint optimization of layout and sections may involve both continuous variables, such as node coordinates, and discrete choices, such as member connectivity and standard section sizes. Constraints may include geometric and detailing requirements for clearances and member angles, limits on stresses and displacements under static loads, and dynamic requirements on natural frequencies. Some tasks call for minimizing mass subject to displacement limits, while others call for minimizing both mass and maximum nodal displacement. These differences affect how the design space is represented and searched and how candidate designs are selected. Even for a single type of structure, a method that yields better solutions on one task may not consistently do so on others.
For each task, engineers must decide which variables to adjust, which solution methods to use, and how to revise the design in response to analysis results. Developing a strategy for each project, implementing it in code, and refining it through repeated trials can require considerable manual effort.

Advances in the ability of large language models (LLMs) to interpret engineering requirements, write programs, and use analysis feedback may help reduce this effort. Qin et al.\ used an LLM to interpret shear wall design requirements and select specialized generation and optimization modules~\citep{qin2024llm}. Chen and Bao used a knowledge graph to guide an LLM in translating natural-language instructions into ETABS operations for model creation, modification, and querying~\citep{chen2026etabs}. Shea et al.\ used an LLM to implement prescribed graph transformation rules for trusses as Python functions~\citep{shea2025grammars}. Jadhav and Barati Farimani used finite element results and the history of evaluated candidates to guide successive revisions of planar trusses~\citep{jadhav2025mechanical}. Together, these capabilities could enable an LLM to write design rules for a given task and revise them in response to design checks.
Building on this work, we investigate how an intelligent design system can autonomously develop a solution strategy for a specific engineering task and refine it as the search progresses.

We adopt the idea of \emph{structure as code}. We use the term \emph{design logic} for the decision rules and computations underlying a design strategy and implement them in code. The code specifies, for example, how to place nodes given support locations and clearance requirements or how to adjust member sections based on internal forces. An LLM can implement different design strategies by writing and revising this code. With the program version, inputs, and execution conditions fixed, the resulting design can be reproduced and independently checked through structural analysis.

Although LLMs can iteratively improve programs using test results or solver performance~\citep{shinn2023reflexion,vanstein2025llamea}, two challenges arise when they write and revise code to design skeletal structures.

The first challenge is to represent design logic in a form that supports local revision and recombination. Tasks differ in the operations they require and in how those operations fit together. Node placement, connectivity, and section sizing depend on one another, so a local edit can invalidate downstream results even when the underlying rules remain applicable. Making data dependencies explicit allows the model to reuse these rules and recompute affected results.

The second challenge is to explore and refine design strategies within a limited budget for structural analysis. Several strategies may yield good solutions to a given task, but their potential for improvement is difficult to assess early in the search. Focusing too soon on the best strategy found so far risks overlooking other promising directions. Pursuing too many directions at once leaves little scope to refine each one. Efficient exploration therefore requires using engineering feedback to decide which directions to pursue and making use of local improvements from different trials.

Units of design logic serve both to organize the design workflow and to explore and refine design strategies. First, separating the logic into independently editable parts with explicit data dependencies lets the model assemble and revise a workflow for each task. Second, the model can explore several directions separately and use engineering feedback to retain and refine promising ones. Even a design that performs poorly overall may contain useful design logic. The model can recombine such logic across branches to develop new strategies. We make three contributions.

\begin{enumerate}
    \item \textbf{A framework for structural design through executable code.} StructCraft enables an LLM to autonomously develop design strategies for different engineering tasks and refine them using feedback from structural analysis and design checks.
    \item \textbf{A composable representation of design logic.} An executable design graph organizes interdependent operations into code blocks that the model can assemble into workflows, revise locally, reuse, and recombine.
    \item \textbf{Branching exploration guided by engineering feedback.} StructCraft uses engineering feedback to select and retain promising search directions and recombines useful design logic across branches to refine strategies within a limited structural analysis budget.
\end{enumerate}

\section{Related Work}
\label{sec:related-work}

\subsection{Computational Methods for Structural Design}

Research on intelligent structural design examines how to generate and improve designs under engineering constraints, from member layout and topology selection to section sizing. Methods differ in their choice of design variables, representation of the design space, and solution strategy.

In truss optimization, the ground-structure method defines a search space from a prescribed set of candidate nodes and members. Mixed-integer programming can also incorporate buildability requirements into the layout search~\citep{fairclough2020layout}. In data-driven methods, graph neural networks can exploit relationships between components. Qin et al.\ used heterogeneous graphs to predict member sizes for concrete frames, while Xia et al.\ jointly determined shear wall and beam layouts on a shared candidate graph. Fei et al.\ used a graph-based surrogate to reduce the cost of performance evaluation in evolutionary search~\citep{qin2025hgnn,xia2025codesign,fei2025gnnea}.

Generative approaches learn relationships between engineering conditions and candidate designs. StructGAN maps architectural drawings to shear wall layouts, and physics-enhanced generative adversarial networks incorporate performance estimates into training~\citep{liao2021structgan,lu2022physicsgan}. Conditional diffusion models represent design conditions and permissible wall locations through feature channels and spatial masks. FrameDiffusion uses conditional latent diffusion to generate column and bracing layouts for steel frames~\citep{gu2024diffusion,li2025framediffusion}.

Reinforcement learning formulates design as a sequence of modifications informed by engineering evaluation. FrameRL uses finite element feedback to learn a policy for resizing steel frame members, and FrameGym integrates structural generation, analysis, performance evaluation, and candidate sections within a common environment~\citep{fu2024framerl,du2025framegym}. FrameMARL and MAFO-3D decompose structures into parts and use local and global feedback to coordinate member design~\citep{fu2026framemarl,du2025mafo3d}. Structural grammars describe the design of a configuration as a sequence of local transformations. Garayalde et al.\ used Monte Carlo tree search to generate and optimize trusses by selecting successive transformations allowed by a truss grammar~\citep{garayalde2025trussmcts}.

The applicability of these methods depends on the representation of the design space, the available design operations, and the training data. For example, candidate nodes and members define the search space in a ground-structure formulation, whereas a structural grammar specifies the local transformations available to modify a layout. Changes in structural form or project requirements often call for a different formulation and solution strategy. How to make these choices autonomously for each task and refine the strategy as design proceeds remains an open question.

\subsection{LLM-Guided Structural Design and Construction}

In architectural and structural design, LLMs have been used to interpret requirements, generate designs, and refine them in response to engineering feedback. ChatHouseDiffusion extracts relationships between rooms from design requirements and uses conditional diffusion to generate and edit floor plans. Qiu et al.\ combined structured text with a language model to generate vector floor plans~\citep{qin2025chathousediffusion,qiu2025floorplan}. Text2BIM generates code that calls building information modeling (BIM) APIs and iteratively revises the model in response to rule checks~\citep{du2026text2bim}. These methods primarily address spatial layout, editable geometry, and model compliance.

In structural engineering workflows, LLMs have been used to operate software, coordinate specialist tasks, and produce design deliverables. Qin et al.\ used an LLM to select modules for shear wall generation and optimization. Across two studies, Chen and Bao investigated multi-agent design and checking of reinforced concrete beams and used a knowledge graph to constrain ETABS modeling and querying operations~\citep{qin2024llm,chen2025rcagents,chen2026etabs}. StructureClaw evaluates modeling and analysis workflows using executable artifacts and chains of supporting evidence. Meng et al.\ connected truss sketch recognition, parametric modeling, and engineering checks to the generation of fabrication documents~\citep{qin2026structureclaw,meng2026truss}. These studies focus on how to carry out defined engineering operations reliably in accordance with the design intent.

Engineering feedback can guide successive design revisions and help determine whether to accept them. Jadhav and Barati Farimani supplied an LLM with previous planar truss designs and their finite element results to guide its next proposal. Luo et al.\ used external verification reports to repair constraint violations, and Jafari-Asl et al.\ paired truss proposals with independent reliability assessment~\citep{jadhav2025mechanical,luo2026verification,jafariasl2027reliability}. In Vibe Building's PE-Loop, the model proposes discrete changes to member sections, topology, and lateral-force-resisting systems. A deterministic physics engine reports constraint margins and determines acceptance~\citep{jiang2026vibebuilding}. In related engineering optimization tasks, TopOptAgents revises topology optimization formulations and code using execution results, and LLM-IDA uses code templates to connect engineering simulation, surrogate modeling, and optimization~\citep{park2026topoptagents,he2026llmida}.

Prior work has used finite element feedback to revise designs iteratively~\citep{jadhav2025mechanical} or generated several alternatives and selected the best one~\citep{luo2026verification}. During material optimization, PE-Loop also compares prescribed combinations of section and material parameters starting from the same feasible design~\citep{jiang2026vibebuilding}. These methods primarily evaluate and select complete designs. A candidate that performs poorly overall may nevertheless contain useful local improvements. How to use engineering feedback to explore alternatives and retain these improvements across trials under a limited analysis budget remains unresolved.

\subsection{LLM-Guided Program Generation and Evolution}

Research on LLM-guided program design examines how to generate executable code from task requirements and refine it using test results or solver performance. CodeT generates multiple implementations and a set of tests for the same task, then selects candidates based on agreement among their execution results~\citep{chen2023codet}. In programming tasks, Reflexion uses unit test results to summarize failures and retains those summaries to guide subsequent revisions~\citep{shinn2023reflexion}.

In automated algorithm design, performance on the target problem guides program evolution. The unit of revision ranges from a single function to an entire algorithm. FunSearch evolves a specified function within a fixed program skeleton~\citep{romeraparedes2024funsearch}. LLaMEA revises entire metaheuristics in response to runtime errors and optimization performance~\citep{vanstein2025llamea}. AlphaEvolve modifies existing programs through code diffs and uses automated evaluations to select revised versions~\citep{novikov2025alphaevolve}.

Evolving several algorithms together also requires accounting for how they interact. LACE evolves a portfolio of complementary heuristics that execute independently through a common task interface and can be effective on different problem instances~\citep{gong2026lace}. CoupleEvo addresses interdependent subproblems and compares sequential, alternating, and joint approaches to evolving their heuristics~\citep{bomer2026coupleevo}. In structural design, Shea et al.\ implemented each predefined truss graph transformation as a separate Python function so that each local design operation could be called independently~\citep{shea2025grammars}.

These studies show how LLMs can explore solution strategies by revising executable programs. In skeletal structural design, one program may place nodes effectively while another excels at sizing members. Reusing these strengths together is challenging because node placement, connectivity, and sizing are interdependent. The open question is how to use structural analyses and design checks to guide exploration and recombine useful parts of different programs within a limited analysis budget.

\section{Methods}
\label{sec:method}

StructCraft treats skeletal structural design as a process of writing and refining executable design programs. A large language model (LLM) develops a strategy for the task at hand and revises it in response to structural analyses and design checks. An executable design graph makes the underlying design logic reusable, and branching exploration allows the model to compare and recombine logic from different trials.

\subsection{Overview of StructCraft}
\label{sec:method-overview}

The operations needed to design a structure and the order in which they are performed vary by task. StructCraft therefore distinguishes two levels of iteration. Within a trial, a design program can repeatedly adjust a candidate structure in response to engineering feedback. In the outer loop, the LLM uses the results of successive trials to revise the program itself.

\begin{figure}[tbp]
    \centering
    \includegraphics[width=\linewidth]{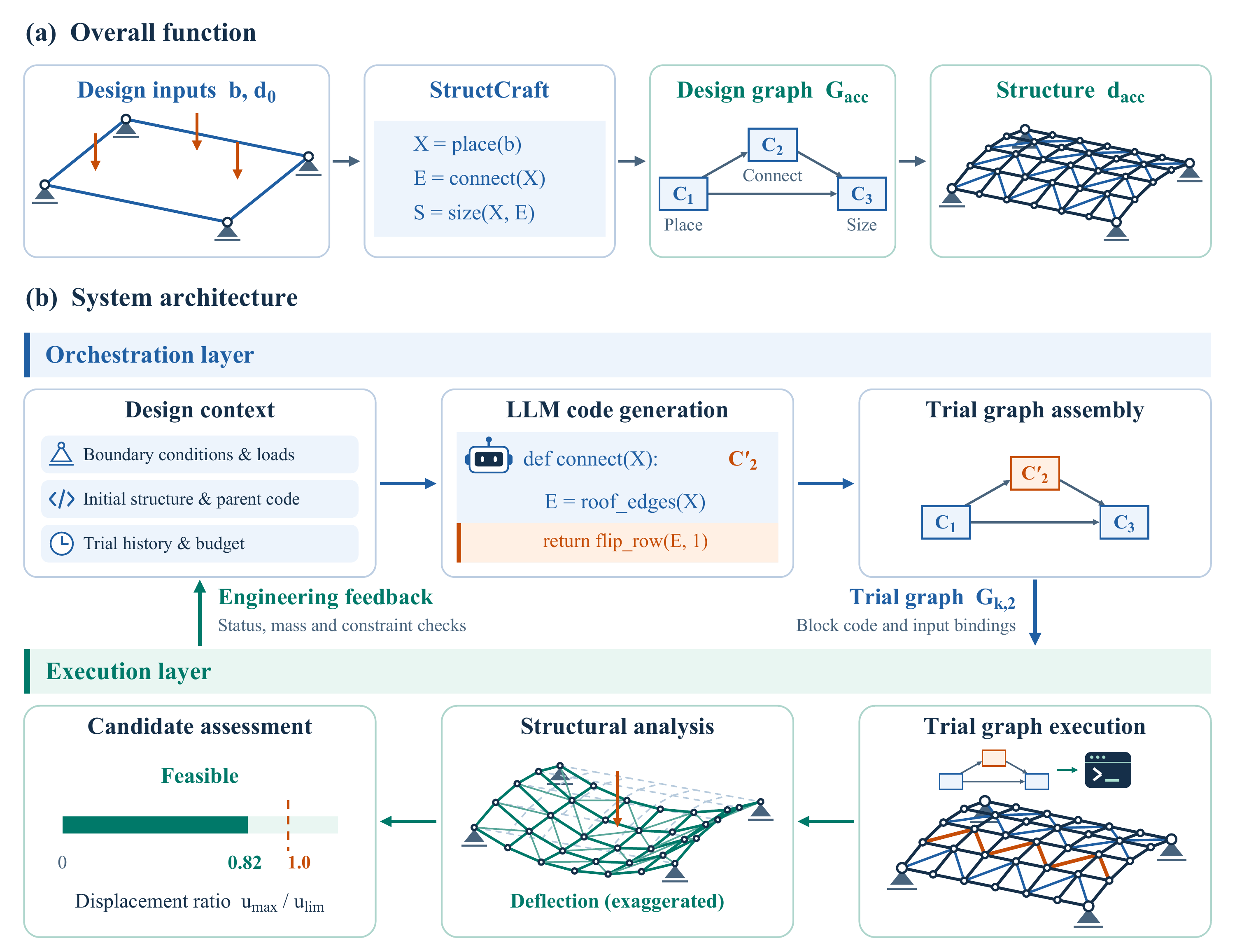}
    \caption{The StructCraft framework. (a) Overall function. (b) System architecture.}
    \label{fig:method-overview}
\end{figure}

Tasks range from sizing members for a fixed layout to jointly determining node positions, member connectivity, and section sizes. Given a task specification \(b\) and initial structural data \(d_0\), StructCraft searches for designs within a prescribed structural analysis budget (Fig.~\ref{fig:method-overview}a). The specification defines the supports, load cases, design limits, and objectives. The initial data supply any prescribed node coordinates, connections, and sections. For mass minimization, the primary task considered here, the outputs are the accepted design \(d_{\mathrm{acc}}\) and its executable design graph \(G_{\mathrm{acc}}\).

An execution harness supports the LLM as it writes, runs, and revises programs (Fig.~\ref{fig:method-overview}b). A general-purpose layer prepares task information and search histories for the model, manages program versions, schedules trials, and allocates the evaluation budget. The structural design environment provides the domain-specific execution layer. It runs the programs, generates candidate structures, performs structural analyses and design checks, and returns engineering feedback.

\subsection{A composable representation of design logic}
\label{sec:method-representation}

A change to one design operation can invalidate downstream results even when the rules used to compute them still apply. To let the model revise individual operations and reuse those rules, StructCraft organizes independently editable code blocks into an executable design graph with explicit data dependencies.

\paragraph{Code blocks and data interfaces.}
\label{sec:method-task}

Code blocks perform computations. Data interfaces describe the data that these computations consume and produce.

\begin{figure}[tbp]
    \centering
    \includegraphics[width=\linewidth]{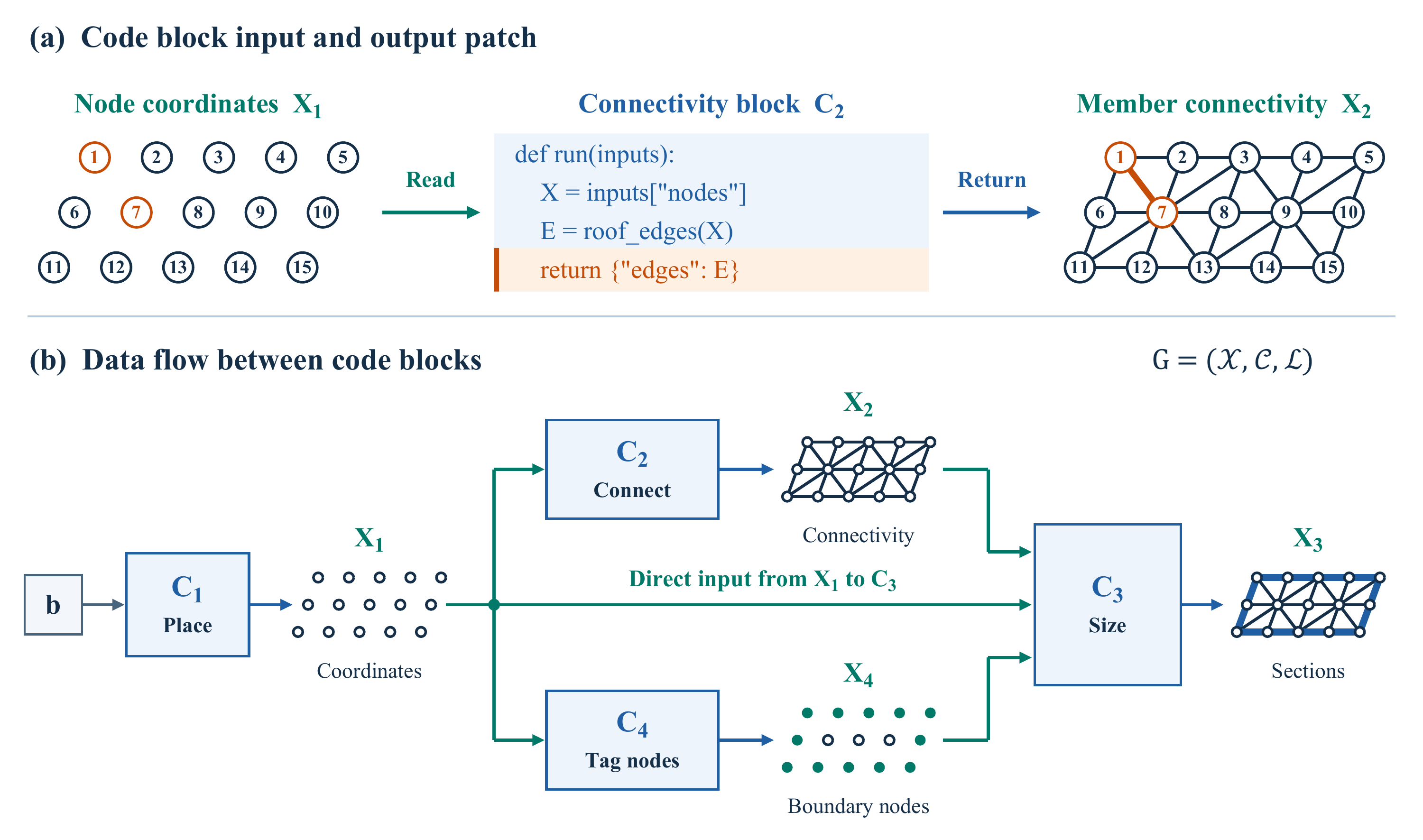}
    \caption{Composable representation of design logic. (a) Connectivity block. (b) Data dependencies among blocks.}
    \label{fig:method-composable-blocks}
\end{figure}

A data interface \(X_i\) can represent node coordinates, member connectivity, section assignments, supports, load cases, or structural responses. The LLM can supplement the predefined interfaces with task-specific intermediate ones. For example, \(X_4\) in Fig.~\ref{fig:method-composable-blocks}b stores node attributes.

A code block \(C_i\) implements one or more design operations and can be edited or replaced independently. Its input and output interfaces declare which data it requires and which fields it may update. For example, the connectivity block \(C_2\) reads node coordinates \(X_1\) and generates member connectivity \(X_2\). The model can assign operations to separate blocks or group them in a single block as the task requires.

\paragraph{Executable design graph.}
The executable design graph links the set of data interfaces \(\mathcal X\) and the set of code blocks \(\mathcal C\) through bindings \(\mathcal L\) that specify the source of each block input. Given the task specification \(b\) and input data \(D\), we write the graph and its execution as
\begin{equation}
    G=(\mathcal X,\mathcal C,\mathcal L),\qquad
    d_G=\operatorname{Exec}(G;b,D).
    \label{eq:method-design-graph}
\end{equation}
Here \(D\) includes the starting design and any previous analysis results referenced by the program, and \(d_G\) is the resulting candidate structure. Several blocks can share an interface, and a block can read from several interfaces (Fig.~\ref{fig:method-composable-blocks}b). Replacing the connectivity block, for example, may leave the sizing rule intact, but the program must reapply that rule to the new set of members.

The graph supports inheritance and recombination at the level of individual blocks. We call an evaluated graph shared by several trials the \emph{parent graph} \(G_k\). The LLM creates a trial version \(G_{k,t}\) by editing selected blocks or their bindings. It can also assemble a new graph from different trial versions. Let \(G[i]\) denote block \(i\) and its bindings, \(I\) the set of block identifiers selected for replacement, and \(s(i)\) the source trial for block \(i\). The recombined graph is defined by
\begin{equation}
    G_k^{\mathrm{mix}}[i]=
    \begin{cases}
        G_{k,s(i)}[i], & i\in I,\\
        G_k[i], & i\notin I.
    \end{cases}
    \label{eq:method-recombination}
\end{equation}
For example, the model can inherit a node placement rule from one trial and a sizing rule from another. Because the graph inherits the rules that generate the structural data, the sizing block can assign sections to the members in the new layout.

\subsection{Branching exploration guided by engineering feedback}
\label{sec:method-search}

The effect of a change often depends on other design decisions. A trial that performs poorly overall may still contain a rule that works well in another combination. To exploit such local improvements within a limited analysis budget, StructCraft explores several directions, compares changes using engineering feedback, and recombines promising rules across trials.

\paragraph{Overview of branching exploration.}
The LLM can start from different versions of a design program. As it revises the program, the versions form a lineage. We call a sequence of revisions that pursues one design direction a \emph{branch}. A branch can span several rounds, each comprising one or more trials. A \emph{trial} consists of executing a candidate design program and recording the outcome. It may involve several structural evaluations.

\begin{figure}[tbp]
    \centering
    \includegraphics[width=\linewidth]{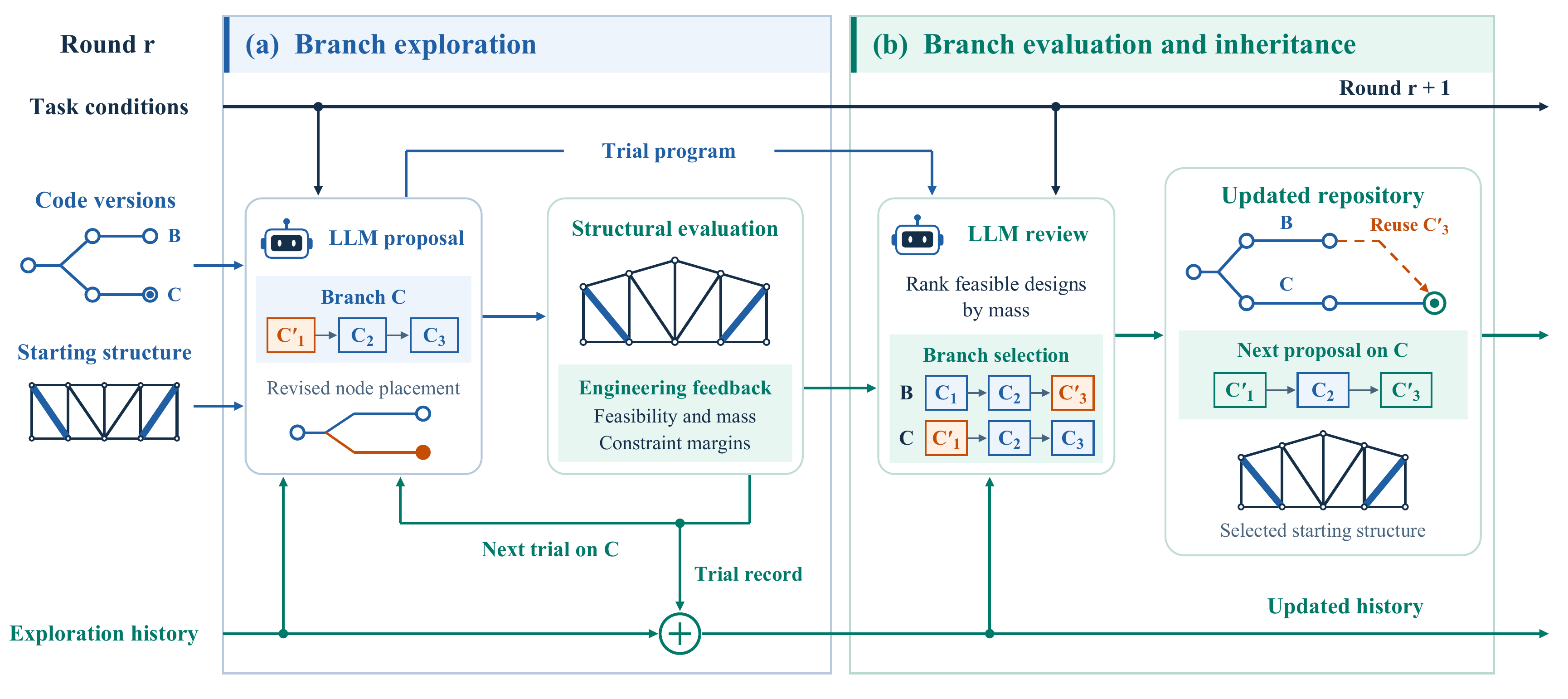}
    \caption{Branching exploration guided by engineering feedback. (a) Trials within a branch. (b) Branch selection and inheritance.}
    \label{fig:method-exploration}
\end{figure}

Figure~\ref{fig:method-exploration} illustrates one round. During exploration, the LLM proposes changes based on the task, available program versions, starting design, and search history. The environment executes the program and returns feedback that can inform the next revision. The harness records each trial. During branch selection and inheritance, it pools the branch histories and combines evaluation results with the model's assessment to select directions, programs, and starting designs for the next round.

The task specification remains fixed across rounds as programs and candidate structures evolve and the search history grows. Each round can follow a single branch or explore several branches in parallel.

\paragraph{Dimensions of engineering feedback.}
To assess the effect of a revision and identify what limits further improvement, the environment reports objective values, constraint satisfaction, and structural responses. For task \(b\) and candidate \(d_G\), the evaluation returns
\begin{equation}
    V(b;d_G)=(\sigma,f,F),
    \label{eq:method-evaluation}
\end{equation}
where \(\sigma\) denotes the evaluation status and \(f\), when available, is the structural mass \(m\) for mass minimization or a vector of objectives for multiobjective tasks. The feedback \(F\) includes constraint violations, governing load cases and locations, margins relative to design limits, and structural responses. If a program fails to generate a complete structure, the environment reports where and why it failed.

The harness also records changes in geometry, sections, objective values, and check results relative to the starting design (Table~\ref{tab:method-feedback}). The task interface and feedback settings determine which fields the model receives. Acceptance always requires checking all prescribed constraints.

\begin{table}[tbp]
    \centering
    \small
    \caption{Types of engineering feedback and their uses.}
    \label{tab:method-feedback}
    \begin{tabular}{@{}>{\raggedright\arraybackslash}p{.22\linewidth}@{\hspace{.03\linewidth}}>{\raggedright\arraybackslash}p{.35\linewidth}@{\hspace{.03\linewidth}}>{\raggedright\arraybackslash}p{.37\linewidth}@{}}
        \toprule
        \textbf{Category} & \textbf{Available information} & \textbf{Use in design} \\
        \midrule
        Status and objective & Feasibility, mass, or stage of failure & Decide whether to fix code, resolve violations, or reduce mass \\
        Governing case and location & Critical load case and corresponding node or member & Locate the parts that constrain the design \\
        Checks and limits & Computed values, limits, utilization ratios, or margins & Estimate the scope for adjustment \\
        Detailed responses & Displacements, internal forces, reactions, or mode shapes & Resize members or modify load paths \\
        Changes from the starting design & Differences in design fields, mass, and check results & Compare changes and select the next step \\
        \bottomrule
    \end{tabular}
\end{table}

\paragraph{Stage 1. Exploration within branches.}
Each branch tests strategies within its evaluation budget and records the operations and their effects. In the first round, the LLM writes a program or revises a reference program using \(b\) and \(d_0\). If a complete starting design is available, the environment evaluates it first so that the model can address violations based on their location and severity.

At the start of subsequent rounds, the harness supplies the available graphs, blocks and input bindings, candidate structures, search history, and remaining budget. The model can choose the program version and starting design independently (Fig.~\ref{fig:method-exploration}a). It can add, delete, edit, or replace blocks and change input bindings. For example, branch C revises the node placement rule by replacing \(C_1\) with \(C'_1\) while retaining the other blocks.

The environment runs the revised program and returns engineering feedback. Within a trial, the program can repeatedly adjust the candidate using the feedback in Eq.~\eqref{eq:method-evaluation}. After each trial, the harness records the design operations, program version, starting design, resulting design, feedback, and number of evaluations. The LLM uses this record to decide how to revise the program next.

To compare alternative changes, the model can start several trials from the same parent graph \(G_k\) and the same starting design. This preserves a common basis for comparison while allowing earlier results to inform later proposals. Trials continue until a stopping criterion is met or the branch exhausts its budget. During parallel exploration, new feedback remains local to each branch until the round ends.

\paragraph{Stage 2. Branch selection and inheritance.}
At the end of each round, the harness collects program versions, candidate structures, and trial records across branches. It uses the evaluation results and the LLM's assessment of the changes to select branches and assign each a program, a starting design, and an evaluation budget for the next round (Fig.~\ref{fig:method-exploration}b).

Branches with feasible solutions take priority. For mass minimization, these branches rank in ascending order of minimum feasible mass. For multiobjective tasks, they rank in descending order of the hypervolume of their feasible nondominated sets. The remaining branches rank in ascending order of constraint violation. Under the hybrid selection rule, the model can also select branches whose strategies complement those already retained. With a fixed budget for the next round, retaining fewer branches increases the average number of evaluations available per branch.

For each retained branch, the LLM considers changes in objective values, governing load cases and locations, check margins, and available structural responses to decide which rules to retain or test further. It can keep the current graph, return to an earlier version, or recombine blocks from trials on different branches using Eq.~\eqref{eq:method-recombination}.

In Fig.~\ref{fig:method-exploration}b, branch B revises the sizing rule and branch C revises node placement. The model retains the placement block \(C'_1\) from C, inherits the sizing block \(C'_3\) from B, and combines both with the original connectivity block \(C_2\). The harness passes this proposal, the chosen starting design, and the relevant search history to the next round.

For example, moving the same nodes reduced mass under one section assignment and increased it under another. The environment therefore runs each recombined program in the next round and checks the complete structure. These evaluations count against the budget. A previous result can be reused only if the program, input data (including referenced records), and execution conditions all match those of the evaluated trial.

Branch selection determines where exploration resumes. Design acceptance determines whether to update the verified result. For mass minimization, the harness records the first feasible design and its graph as \((d_{\mathrm{acc}},G_{\mathrm{acc}})\). A later candidate replaces both records only if it passes all checks and reduces mass by more than a prescribed tolerance. Exploration can thus resume from a heavier design while the lighter accepted design remains on record.

At termination, StructCraft considers results from all branches, including those discontinued earlier. It returns the accepted design and its program for mass minimization or the feasible nondominated set for multiobjective tasks. If no feasible design was found, it reports the unsatisfied constraints and the magnitude of each violation.

\begingroup
\renewcommand{\texttt}[1]{{\ttfamily\hyphenchar\font=45\relax #1}}
\section{Experiments}
\label{sec:experiments}
\newcommand{\experimentTableStyle}[1]{\centering
  \renewcommand{\baselinestretch}{1}\footnotesize
  \setlength{\tabcolsep}{#1}\renewcommand{\arraystretch}{1.02}}

\newcommand{\benchmarkTable}{
\begin{table}[p]
\caption{Overview of the published benchmarks.}\label{tab:exp-overview}
\experimentTableStyle{2pt}
\begin{tabular}{@{}lllcrl@{}}
\toprule
ID & Source & Structure & Dim. & Nodes/bars & Variables\\
\midrule
G1-01 & MRF-2D Ex. 1~\cite{du2025framegym} & Steel frame & 2D & 9/10 & D\\
G1-02 & MRF-2D Ex. 2~\cite{du2025framegym} & Steel frame & 2D & 6/6 & D\\
G1-03 & CBF-2D Ex. 1~\cite{du2025framegym} & Braced frame & 2D & 9/14 & D\\
G1-04 & CBF-2D Ex. 2~\cite{du2025framegym} & Braced frame & 2D & 6/10 & D\\
G1-05 & Comp Ex. 1~\cite{du2025framegym} & Single member & -- & 2/1 & D\\
G1-06 & Comp Ex. 2~\cite{du2025framegym} & Single member & -- & 2/1 & D\\
G1-07 & Multi-Comp Ex. 1~\cite{du2025framegym} & Member set & -- & 10/5 & D\\
G1-08 & Multi-Comp Ex. 2~\cite{du2025framegym} & Member set & -- & 10/5 & D\\
\addlinespace[4pt]
G2-01 & 17 Bar~\cite{ozturk2023truss} & Plane truss & 2D & 9/17 & C\\
G2-02 & 18 Bar~\cite{ozturk2023truss} & Plane truss & 2D & 11/18 & C, coordinates\\
G2-03 & 200 Bar~\cite{ozturk2023truss} & Plane truss & 2D & 77/200 & C\\
G2-04 & 25 Bar~\cite{ozturk2023truss} & Truss tower & 3D & 10/25 & C\\
G2-05 & 72 Bar~\cite{ozturk2023truss} & Truss tower & 3D & 20/72 & C\\
G2-06 & 120 Bar~\cite{ozturk2023truss} & Truss dome & 3D & 49/120 & C\\
G2-07 & 10 Bar~\cite{ozturk2023truss} & Plane truss & 2D & 6/10 & C\\
G2-08 & 37 Bar~\cite{ozturk2023truss} & Plane truss & 2D & 20/37 & C, coordinates\\
G2-09 & 52 Bar~\cite{ozturk2023truss} & Truss dome & 3D & 21/52 & C, coordinates\\
G2-10 & A47-64~\cite{fakhimi2022discrete} & Transmission tower & 2D & 22/47 & D\\
G2-11 & A160-42~\cite{kaveh2016steeltowers} & Transmission tower & 3D & 52/160 & D\\
G2-12 & A52-64~\cite{pham2024efficienttruss} & Truss tower & 2D & 20/52 & D\\
G2-13 & A72-32~\cite{sadollah2015truss} & Truss tower & 3D & 20/72 & D\\
G2-14 & A200-30~\cite{fakhimi2022discrete} & High-rise truss & 2D & 77/200 & D\\
\addlinespace[4pt]
G3-01 & 17-Bar~\cite{du2023autotruss} & Plane truss & 2D & 6/8 & C, free layout\\
G3-02 & Cantilever Sundial~\cite{du2023autotruss} & Space truss & 3D & 8/15 & D, free layout\\
G3-03 & 10-Bar (Load I)~\cite{du2023autotruss} & Plane truss & 2D & 6/8 & C, free layout\\
G3-04 & 10-Bar (Load II)~\cite{du2023autotruss} & Plane truss & 2D & 7/10 & C, free layout\\
G3-05 & Ex. 6 (25-bar)~\cite{rahami2008truss} & Truss tower & 3D & 10/25 & D, shape, bar removal\\
G3-06 & Ex. 5 (15-bar)~\cite{rahami2008truss} & Plane truss & 2D & 8/15 & D, shape, bar removal\\
G3-07 & 39-bar two-tier truss~\cite{tejani2018truss} & Two-tier truss & 2D & 12/39 & C, shape, bar removal\\
\bottomrule
\end{tabular}
\par\smallskip{\scriptsize G1: steel frames and members. G2: fixed connectivity. G3: variable topology.\\ C and D denote continuous and discrete sizing. Free layout allows changes to node positions and connectivity.\par}
\end{table}
}

\newcommand{\shellBenchmarkTable}{
\begin{table}[!htbp]
\caption{Overview of the roof design problems developed for this study.}\label{tab:exp-shell-overview}
\experimentTableStyle{4pt}
\begin{tabular}{@{}llll@{}}
\toprule
ID & Roof problem & ID & Roof problem\\
\midrule
G4-01 & Barrel vault with equipment clearance & G4-07 & Roof with offset supports\\
G4-02 & Flat grid with eccentric patch load & G4-08 & Folded ridge roof\\
G4-03 & Shallow dome with central clearance & G4-09 & Cantilever with eccentric tip load\\
G4-04 & Saddle roof with two eccentric loads & G4-10 & Single-layer gridshell with patch load\\
G4-05 & Roof with courtyard opening & G4-11 & Ring-supported double-layer dome\\
G4-06 & Notched roof with passage clearance & G4-12 & Ring-supported single-layer gridshell\\
\bottomrule
\end{tabular}
\par\smallskip{\scriptsize All roofs allow free three-dimensional layouts and discrete section selection.\par}
\end{table}
}

\newcommand{\frameTable}{
\begin{table}[!htbp]
\caption{Mass comparison for steel frames and members (kg).}\label{tab:result-2}
\experimentTableStyle{8pt}
\begin{tabular}{@{}llrrr@{}}
\toprule
ID & Problem & GA & RL & StructCraft\\
\midrule
G1-01 & MRF-2D Ex. 1 & 4486.3 & 3729.2\phantom{00} & 2343.61\\
G1-02 & MRF-2D Ex. 2 & 1961.0 & 1470.6\phantom{00} & 1046.58\\
G1-03 & CBF-2D Ex. 1 & 2533.9 & 2532.8\phantom{00} & 1099.64\\
G1-04 & CBF-2D Ex. 2 & 2319.2 & 2230.3\phantom{00} & 893.42\\
G1-05 & Comp Ex. 1 & 571.6 & 571.6\phantom{00} & 377.10\\
G1-06 & Comp Ex. 2 & 307.1 & 307.1\phantom{00} & 254.22\\
G1-07 & Multi-Comp Ex. 1 & 3213.3 & 3338.5\phantom{00} & 2605.35\\
G1-08 & Multi-Comp Ex. 2 & 2610.4 & 2401.895 & 1480.93\\
\bottomrule
\end{tabular}
\end{table}
}

\newcommand{\trussTable}{
\begin{table}[!htbp]
\caption{Mass comparison for trusses with fixed connectivity (kg).}\label{tab:result-1}
\experimentTableStyle{5pt}
\begin{tabular}{@{}lllrr@{}}
\toprule
ID & Problem & Baseline method & Published & StructCraft\\
\midrule
G2-01 & 17 Bar~\cite{ozturk2023truss} & SHADE~\cite{ozturk2023truss} & 1171.13\phantom{0} & 1171.13\\
 &  & EB-A-SHADE~\cite{renkavieski2021truss} & 1171.13\phantom{0} & \\
\addlinespace[3pt]
G2-02 & 18 Bar~\cite{ozturk2023truss} & LSHADE-CnEpSin~\cite{ozturk2023truss} & 2043.85\phantom{0} & 2043.85\\
 &  & LSHADE-EpSin~\cite{ozturk2023truss} & 2043.85\phantom{0} & \\
\addlinespace[3pt]
G2-03 & 200 Bar~\cite{ozturk2023truss} & LSHADE-EpSin~\cite{ozturk2023truss} & 11543.98\phantom{0} & 11543.95\\
\addlinespace[3pt]
G2-04 & 25 Bar~\cite{ozturk2023truss} & LSHADE-CnEpSin~\cite{ozturk2023truss} & 247.28\phantom{0} & 247.28\\
 &  & FDB-AGDE Case 2~\cite{ozturk2023truss} & 247.28\phantom{0} & \\
\addlinespace[3pt]
G2-05 & 72 Bar~\cite{ozturk2023truss} & SHADE~\cite{ozturk2023truss} & 172.19\phantom{0} & 172.19\\
 &  & EB-A-SHADE (Case 1)~\cite{renkavieski2021truss} & 172.19\phantom{0} & \\
\addlinespace[3pt]
G2-06 & 120 Bar~\cite{ozturk2023truss} & FDB-AGDE Case 2~\cite{ozturk2023truss} & 15081.69\phantom{0} & 15081.69\\
 &  & EB-A-SHADE~\cite{renkavieski2021truss} & 15081.69\phantom{0} & \\
\addlinespace[3pt]
G2-07 & 10 Bar~\cite{ozturk2023truss} & LSHADE-EpSin~\cite{ozturk2023truss} & 552.04\phantom{0} & 552.04\\
 &  & SHADE~\cite{ozturk2023truss} & 552.04\phantom{0} & \\
\addlinespace[3pt]
G2-08 & 37 Bar~\cite{ozturk2023truss} & LSHADE-CnEpSin~\cite{ozturk2023truss} & 361.84\phantom{0} & 361.84\\
 &  & LSHADE-EpSin~\cite{ozturk2023truss} & 361.84\phantom{0} & \\
\addlinespace[3pt]
G2-09 & 52 Bar~\cite{ozturk2023truss} & SHADE~\cite{ozturk2023truss} & 200.92\phantom{0} & 200.92\\
 &  & LSHADE~\cite{ozturk2023truss} & 200.92\phantom{0} & \\
\addlinespace[3pt]
G2-10 & A47-64~\cite{fakhimi2022discrete} & Full MILO~\cite{fakhimi2022discrete} & 1075.99\phantom{0} & 1075.99\\
 &  & GA~\cite{dillen2021performance} & 1075.99\phantom{0} & \\
\addlinespace[3pt]
G2-11 & A160-42~\cite{kaveh2016steeltowers} & MMSM~\cite{kaveh2016steeltowers} & 1329.715 & 1329.72\\
 &  & AdaBoost-DE~\cite{nguyen2021transmissiontowers} & 1336.634 & \\
\addlinespace[3pt]
G2-12 & A52-64~\cite{pham2024efficienttruss} & hGMO~\cite{pham2024efficienttruss} & 1902.605 & 1902.61\\
 &  & HHS~\cite{cheng2016harmonytruss} & 1902.605 & \\
\addlinespace[3pt]
G2-13 & A72-32~\cite{sadollah2015truss} & WCA~\cite{sadollah2015truss} & 174.88\phantom{0} & 174.88\\
 &  & IMBA~\cite{sadollah2015truss} & 174.88\phantom{0} & \\
\addlinespace[3pt]
G2-14 & A200-30~\cite{fakhimi2022discrete} & Job search with genetic operators~\cite{serpik2020discrete} & 12245.36\phantom{0} & 12245.37\\
 &  & NS-MILO~\cite{fakhimi2022discrete} & 12245\phantom{0} & \\
\bottomrule
\end{tabular}
\end{table}
}

\newcommand{\layoutTable}{
\begin{table}[!htbp]
\caption{Mass comparison for trusses with variable topology (kg).}\label{tab:result-3}
\experimentTableStyle{4pt}
\begin{tabular}{@{}lllrr@{}}
\toprule
ID & Problem & Baseline method & Published & StructCraft\\
\midrule
G3-01 & 17-Bar~\cite{du2023autotruss} & AutoTruss~\cite{du2023autotruss} & 1378\phantom{.00} & 1143.88\\
 &  & AlphaTruss~\cite{du2023autotruss} & 1408\phantom{.00} & \\
\addlinespace[3pt]
G3-02 & Cantilever Sundial~\cite{du2023autotruss} & AutoTruss ($p=9$)~\cite{du2023autotruss} & 28.8\phantom{0} & 22.17\\
 &  & KR-UCT ($p=9$)~\cite{du2023autotruss} & 37.2\phantom{0} & \\
\addlinespace[3pt]
G3-03 & 10-Bar (Load I)~\cite{du2023autotruss} & AutoTruss~\cite{du2023autotruss} & 2114\phantom{.00} & 1500.02\\
\addlinespace[3pt]
G3-04 & 10-Bar (Load II)~\cite{du2023autotruss} & AutoTruss~\cite{du2023autotruss} & 1337\phantom{.00} & 866.72\\
\addlinespace[3pt]
G3-05 & Ex. 6 (25-bar)~\cite{rahami2008truss} & AHEFA~\cite{lieu2022truss} & 51.87 & 51.87\\
 &  & TLBO~\cite{tejani2018truss} & 51.87 & \\
\addlinespace[3pt]
G3-06 & Ex. 5 (15-bar)~\cite{rahami2008truss} & Firefly~\cite{miguel2013firefly} & 33.72 & 31.77\\
 &  & Force method + GA~\cite{rahami2008truss} & 34.06 & \\
\addlinespace[3pt]
G3-07 & 39-bar two-tier truss~\cite{tejani2018truss} & IPVS~\cite{tejani2018truss} & 84.29 & 82.42\\
 &  & ITLBO~\cite{tejani2018truss} & 87.00 & \\
\bottomrule
\end{tabular}
\end{table}
}

\newcommand{\shellTable}{
\begin{table}[!htbp]
\caption{Mass comparison for roof structures (kg).}\label{tab:result-4}
\experimentTableStyle{3pt}
\begin{tabular}{@{}llrr@{}}
\toprule
ID & Roof problem & Direct & StructCraft\\
\midrule
G4-01 & Barrel vault with equipment clearance & 2112.68 & 983.19\\
G4-02 & Flat grid with eccentric patch load & 3248.98 & 1601.01\\
G4-03 & Shallow dome with central clearance & 4894.54 & 1969.64\\
G4-04 & Saddle roof with two eccentric loads & 5863.30 & 2348.42\\
G4-05 & Roof with courtyard opening & 5835.58 & 2334.64\\
G4-06 & Notched roof with passage clearance & 5826.44 & 2473.46\\
G4-07 & Roof with offset supports & 7304.78 & 2645.36\\
G4-08 & Folded ridge roof & 6573.26 & 3123.34\\
G4-09 & Cantilever with eccentric tip load & 1208.82 & 486.15\\
G4-10 & Single-layer gridshell with patch load & 2001.22 & 689.06\\
G4-11 & Ring-supported double-layer dome & 6280.78 & 1986.35\\
G4-12 & Ring-supported single-layer gridshell & 2120.06 & 743.49\\
\bottomrule
\end{tabular}
\end{table}
}

We first assess how much StructCraft can reduce structural mass across design tasks and how its results on large-scale discrete optimization problems compare with the winning competition entries. We then examine the resulting structures and programs to see how the model translates engineering requirements into rules for node placement, connectivity, and section sizing. Finally, we isolate the contributions of composable code blocks and branching exploration and examine the effects of the base model, exploration budget, and engineering feedback.

\subsection{Experimental setup}
\label{sec:experiments-setup}

\paragraph{Published benchmarks.}
Section sizing, shape optimization, and topology design place different demands on the search strategy. We therefore group the 29 published benchmarks by structural system and permitted design variables (Table~\ref{tab:exp-overview}).

The first group (G1) comprises eight steel frame and member sizing problems from FrameGym~\cite{du2025framegym}. Member layouts and lengths are fixed. The designer selects from 291 H-sections subject to the applicable limits on strength, slenderness, and width-to-thickness ratios. Complete frames must also satisfy interstory drift limits. We used OpenSees to analyze complete frames and checked sections directly when member forces were given.

The second group (G2) comprises 14 problems involving trusses with fixed connectivity, including plane and space trusses, transmission towers, and truss domes. The first nine problems have continuous cross-sectional areas. G2-02, G2-08, and G2-09 also allow nodal coordinates to vary subject to the prescribed symmetry conditions~\cite{ozturk2023truss}. The remaining five require a discrete section choice for each member group~\cite{fakhimi2022discrete,kaveh2016steeltowers,pham2024efficienttruss,sadollah2015truss}. Depending on the problem, constraints govern stress, displacement, buckling, or natural frequencies.

The third group (G3) comprises seven problems involving trusses with variable topology. G3-01 to G3-04 allow free placement of nodes and members~\cite{du2023autotruss}. In G3-05 to G3-07, the designer removes individual members or entire groups from a prescribed ground structure~\cite{rahami2008truss,tejani2018truss}. The node and member counts in the table refer to the reference layouts for the first four problems and the initial ground structures for the last three. In G3-04, each of two upper-chord nodes carries an upward point load of 222.4~kN.

\benchmarkTable

\paragraph{Roof structures developed for this study.}
To test whether the model can reduce mass while meeting architectural requirements, we developed 12 roof problems (G4, Table~\ref{tab:exp-shell-overview}). Designers can vary node positions and connectivity and choose one of three circular hollow sections for each member. In addition to stress, displacement, and buckling limits, the designs must meet requirements for roof coverage, deck support spacing, member lengths, and angles between members. For example, members of a barrel roof must clear an equipment zone, while a roof over a courtyard must preserve the opening and support its edges. Appendix~\ref{app:bench-shell} specifies the geometry, supports, loads, and design limits for each problem.

\shellBenchmarkTable

\paragraph{Model and performance metric.}
Unless otherwise specified, we used \texttt{gpt-6.2-sol} as the base model for all 41 problems and allowed 50 outer rounds per problem, with up to 100 simulation requests per round. The objective in each case was to minimize structural mass subject to all prescribed constraints.

To compare problems of different scales, we define $M_i$ as the lowest mass among designs for problem $i$ that passed independent verification across all experimental configurations. If the lightest feasible design in run $j$ has mass $m_{ij}$, the run receives a score of $q_{ij}=M_i/m_{ij}$. A run that yields no feasible design scores zero. A score close to 1 indicates a mass close to the lowest observed for that problem.

\paragraph{ISCSO problems.}
The International Student Competition in Structural Optimization (ISCSO) requires participants to size individual members of a steel space truss within a prescribed budget of function evaluations. Node positions, connectivity, and supports are fixed. The competition provides a black-box evaluator that returns objective values and aggregate constraint violations without reporting member stresses or nodal displacements.

We conducted a retrospective evaluation on the six problems from 2021 through 2026. Each member can independently take one of 37 tubular sections. The 2021--2023 and 2026 problems minimize mass subject to stress and displacement limits. The 2024 and 2025 problems jointly minimize mass and maximum nodal displacement subject to stress limits. For each of these two years, we pooled the designs satisfying the stress limits and extracted the nondominated set. We computed hypervolume (HV) using reference points of $(57319,10.5)$ for 2024 and $(71666.5,12)$ for 2025, with mass in kg and displacement in mm. HV measures the region of objective space dominated by the solution set and bounded by the reference point. For a fixed reference point, larger values indicate better performance.

\paragraph{Search settings and evaluation budgets for ISCSO.}
We used \texttt{gpt-6.3-astra} with medium reasoning effort. The search began with 128 parallel branches. After successive batches of evaluations, we reduced the number of branches to 64, 32, 16, and finally 8. All eight continued in subsequent batches.

One function evaluation (FE) corresponds to a call to the official MATLAB evaluator that checks a complete section vector under three load cases. We applied each year's FE limit to the critical path that produced the reported design or solution set. For 2024 and 2025, the search resumed from existing fronts, and reused evaluations counted toward the path totals. In 2026, some crossover parents came from other branches. The path totals exclude the cost of generating those parents and the cost of branches discarded during development. The comparison therefore concerns final design mass and HV. It does not establish relative search efficiency at equal total cost.

\subsection{Performance on the benchmark problems}
\label{sec:experiments-baselines}
\label{sec:experiments-public}

For each problem, we report the best feasible design found by StructCraft across all experimental configurations. On the 29 published benchmarks, we compare this design with the lightest result reported in the studies listed for that problem, converting imperial units using $1~\mathrm{lb}=0.45359237~\mathrm{kg}$. For the 12 roof problems, we use designs generated directly by the same base model as the reference.

\paragraph{Steel frames and members.}
On all eight FrameGym problems, StructCraft produced lighter designs than the better of the reported genetic algorithm (GA) and reinforcement learning (RL) solutions, with mass reductions of 17.2\% to 59.9\% (Table~\ref{tab:result-2}). The advantage extended across discrete sizing tasks involving individual members, groups of members, and entire frames.

\frameTable

\paragraph{Trusses with fixed connectivity.}
Based on the values in Table~\ref{tab:result-1}, the relative difference in mass between StructCraft and the lightest published design was below 0.01\% on each of the 14 problems. The same framework thus achieved results comparable to those of specialized methods for continuous sizing, discrete section selection, and shape optimization with frequency constraints.

\trussTable

\paragraph{Trusses with variable topology.}
On all four problems with unrestricted node placement and connectivity, StructCraft reduced mass by 17.0\% to 35.2\% relative to the lightest published designs (Table~\ref{tab:result-3}). On the three problems involving member removal from a prescribed ground structure, it matched the lightest published design in one case and reduced mass by 5.8\% and 2.2\% in the other two. The largest reductions in this group occurred when the program could determine both node positions and connectivity.

\layoutTable

\paragraph{Roof structures.}

To compare programmatic search with a typical feasible design generated directly by the model, we gave the same base model only the problem statement and asked it to generate 60 independent designs per problem without feedback. Table~\ref{tab:result-4} compares the median mass of the designs that passed verification with the minimum feasible mass achieved by StructCraft.

On all 12 problems, the lightest StructCraft design met the deck support, spatial, and mechanical requirements and weighed less than the median feasible design generated directly. Mass reductions ranged from 50.7\% to 68.4\%, with a median of 59.9\%.

\shellTable

In summary, StructCraft found feasible designs for all 41 problems. On the 29 published benchmarks, it reduced mass by 2.2\% to 59.9\% relative to the lightest published baselines on eight steel frame and member problems and six variable-topology truss problems. Its results on the other 15 problems closely matched the published values.

\subsection{Performance on large-scale structural optimization competition problems}
\label{sec:experiments-iscso}

The largest truss in the published benchmarks has 200 members. The six ISCSO problems require an independent choice among 37 sections for each of 264 to 576 members. Resizing one member can redistribute internal forces throughout the truss. These discrete choices are therefore coupled, but the black-box evaluator returns only objective values and aggregate constraint violations, without identifying which members or nodes govern the design. We compared StructCraft with the published winning entry for each year.

\paragraph{Comparison with the winning entries.}
We solved the 2021--2026 problems retrospectively using the settings in Section~\ref{sec:experiments-setup}. Table~\ref{tab:iscso-results} reports each difference as the StructCraft result minus the published winning result. StructCraft improved on the winning result in all six years. The minimum feasible mass was 0.26\% to 2.44\% lower on the four single-objective problems. The HV of the feasible nondominated set was 1.07\% higher in 2024 and 2.45\% higher in 2025. Figure~\ref{fig:best-iscso} in Appendix~\ref{app:iscso-designs} shows the lightest feasible design found for each year.

\begin{table}[htbp]
\caption{Comparison of StructCraft with the published ISCSO winning results.}
\label{tab:iscso-results}
\experimentTableStyle{2pt}
\begin{tabular*}{\linewidth}{@{\extracolsep{\fill}}lcclrrr@{}}
\toprule
Problem & \shortstack{Nodes\\(total/supported/loaded)} & Variables & Metric & Winner & StructCraft & Difference\\
\midrule
\href{https://www.brightoptimizer.com/winner-of-iscso-2021/}{ISCSO-2021} & 105 / 15 / 90 & 345 & Mass $\downarrow$ (kg) & 3977.26 & 3926.13 & $-51.13$ \\
\href{https://www.brightoptimizer.com/winner-of-iscso-2022/}{ISCSO-2022} & 98 / 10 / 88 & 336 & Mass $\downarrow$ (kg) & 5976.51 & 5961.11 & $-15.40$ \\
\href{https://www.brightoptimizer.com/winner-of-iscso-2023/}{ISCSO-2023} & 92 / 8 / 84 & 284 & Mass $\downarrow$ (kg) & 6619.66 & 6590.15 & $-29.51$ \\
\href{https://www.brightoptimizer.com/winner-of-iscso-2024/}{ISCSO-2024} & 88 / 8 / 80 & 264 & HV $\uparrow$ ($\mathrm{kg}\!\cdot\!\mathrm{mm}$) & 475473 & 480541 & $+5068$ \\
\href{https://www.brightoptimizer.com/winner-of-iscso-2025/}{ISCSO-2025} & 92 / 10 / 82 & 311 & HV $\uparrow$ ($\mathrm{kg}\!\cdot\!\mathrm{mm}$) & 636740 & 652312 & $+15572$ \\
\href{https://www.brightoptimizer.com/winner-of-iscso-2026/}{ISCSO-2026} & 211 / 30 / 181 & 576 & Mass $\downarrow$ (kg) & 14144.25 & 13799.14 & $-345.11$ \\
\bottomrule
\end{tabular*}
\end{table}

\paragraph{Adapting the search strategy for large discrete sizing problems.}

Figure~\ref{fig:iscso-progress} shows how the minimum feasible mass or hypervolume (HV) changed with the cumulative number of function evaluations (FEs) along the critical path for each problem. On the largest problem (2026), the program first used changes in constraint violations after resizing groups of members to predict the effects of combined changes. It then repaired violations one member at a time. The program then enumerated combinations of member groups from two candidate designs and tried combining section assignments from several designs. Neither step reduced mass further. It therefore selected a new set of lightweight designs with small violations and rebuilt the table of group responses. The minimum feasible mass fell by a further 75.70~kg.

The bi-objective problems also require low mass across a range of displacement levels. In 2024, for example, the program recombined section assignments from neighboring designs to fill gaps in the front and checked each new structure in full. These examples illustrate how StructCraft can adapt its strategy using changes in aggregate feedback, even without member-level responses, to reduce the mass of individual designs and improve the trade-off between mass and displacement.

\begin{figure}[htbp]
\centering
\includegraphics[width=\linewidth]{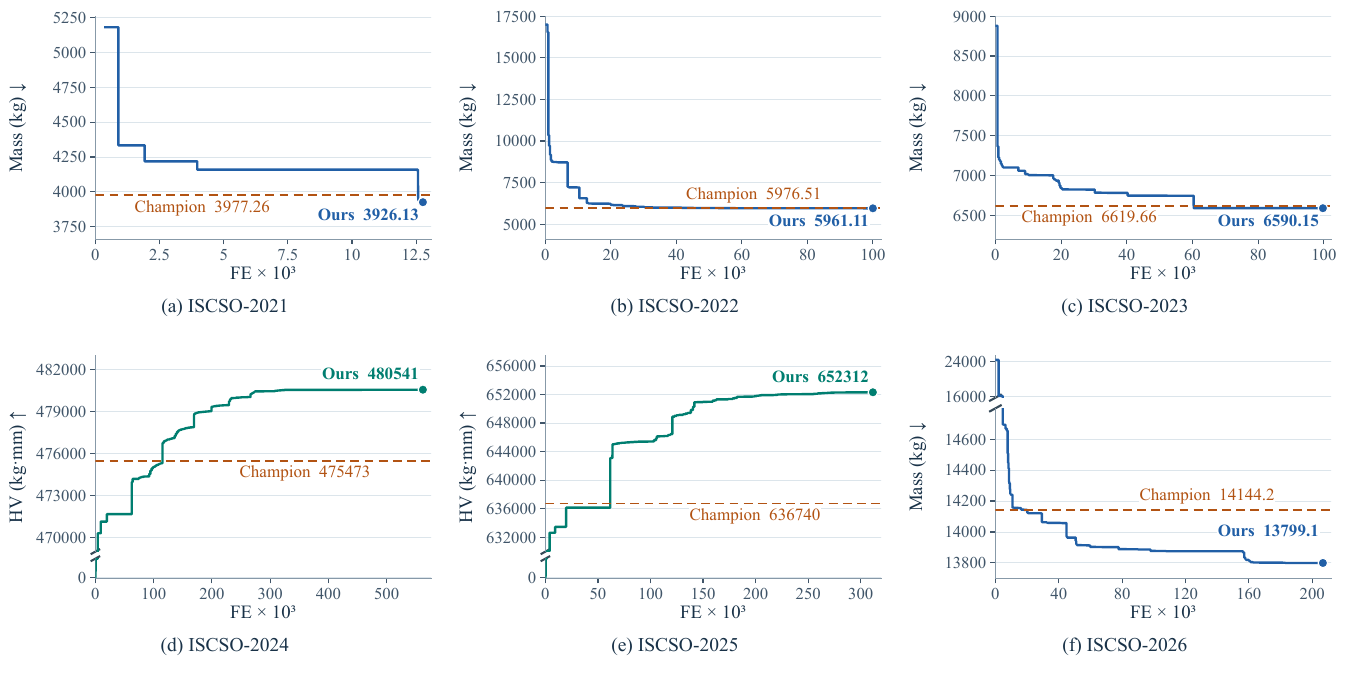}
\caption{Search progress on the 2021--2026 ISCSO problems.}
\label{fig:iscso-progress}
\end{figure}

\subsection{Analysis of representative designs}
\label{sec:experiments-case-trajectories}

To examine how StructCraft arranges members under prescribed boundary conditions, we selected three of the 41 feasible designs. These were the Cantilever Sundial (G3-02), the ring-supported double-layer dome (G4-11), and the ring-supported single-layer gridshell (G4-12) (Fig.~\ref{fig:exp-structures}). The cantilever allows free node placement and connectivity. For the roofs, the problems specify coverage and chord layers, leaving the program to determine the grid and connectivity. Figures~\ref{fig:best-g1}--\ref{fig:best-g4} in Appendix~\ref{app:best-designs} show all designs.

\begin{figure}[htbp]
\centering
\includegraphics[width=\linewidth]{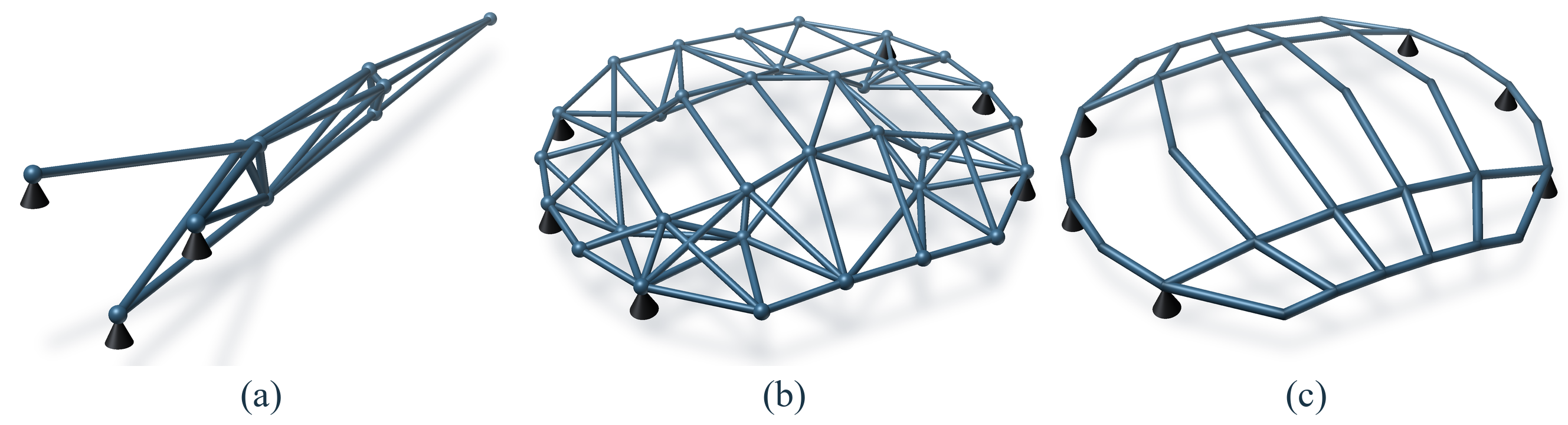}
\caption{Representative structural layouts. (a) Cantilever Sundial. (b) Ring-supported double-layer dome. (c) Ring-supported single-layer gridshell.}\label{fig:exp-structures}
\end{figure}

The Cantilever Sundial extends from the supports to the free end as a continuous space truss in which adjacent tetrahedra share a triangular face. The two roofs span their support rings in different ways. G4-11 requires two layers of coverage. Its lower chord consists of disconnected segments linked to the upper layer by diagonal web members. G4-12 permits only an upper layer. Four longitudinal ribs span the roof, with transverse members concentrated near the rib ends, leaving elongated cells at midspan.
Although the problems prescribe support locations and coverage, they leave scope for alternative connections. The segmented lower chord and elongated midspan cells illustrate how StructCraft can develop novel connectivity patterns while satisfying coverage requirements and structural checks.

\subsection{Design strategies developed by the model}
\label{sec:experiments-code}

To examine how the model translates engineering requirements into executable operations, we classified the 41 archived programs by the variables they modify, their iterative procedures, and the structural feedback they use (Fig.~\ref{fig:exp-class}). Each program was counted once in each panel. We treated direct screening as a distinct method and classified programs that used several types of feedback by the most detailed type they used. We then traced data flow and decisions across blocks in four programs.

\begin{figure}[htbp]
\centering
\includegraphics[width=\linewidth]{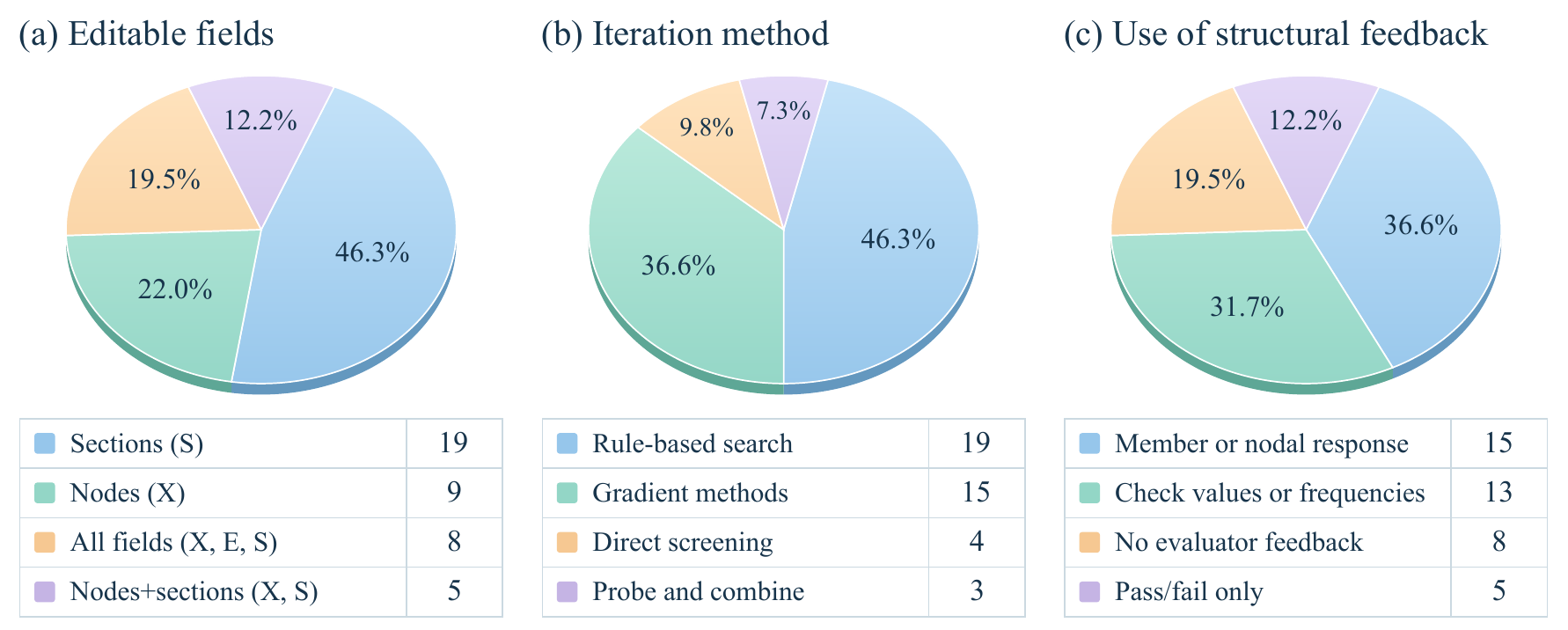}
\caption{Classification of 41 design programs. (a) Design variables. (b) Iterative methods. (c) Structural feedback.}\label{fig:exp-class}
\end{figure}

The programs used the available degrees of freedom selectively. Nineteen changed only sections, whereas eight changed node positions, connectivity, and sections together. In G3-06, the program moved nodes only, even though member removal was permitted. Solution strategies ranged from direct section screening under prescribed forces to rule-based search, gradient-based updates, and combinations of individual trial changes. Fifteen programs used detailed member or node responses to select and assess subsequent changes.

Figure~\ref{fig:exp-cases} illustrates four decision processes involving continuous optimization after topology changes, frequency constraints, combinations of discrete sections, and the addition and removal of roof members.

\begin{figure}[htbp]
\centering
\includegraphics[width=\linewidth]{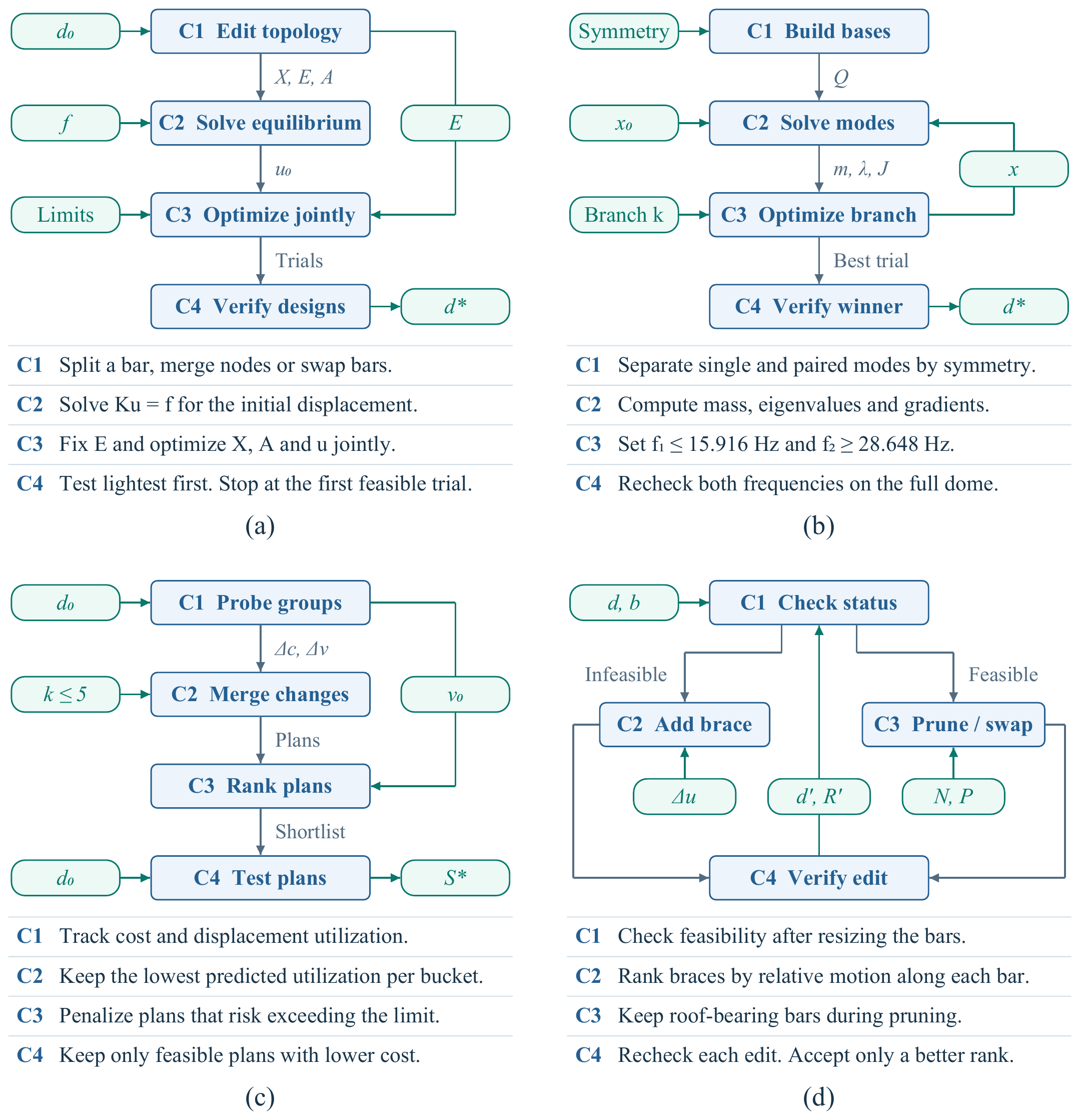}
\caption{Code blocks and data dependencies in four design programs. (a) Planar truss. (b) Dome. (c) Space truss tower. (d) Double-layer dome.}\label{fig:exp-cases}
\end{figure}

\paragraph{Coupled optimization after a topology change.}
In G3-03, splitting members to insert nodes, merging nodes, or replacing members changes the equilibrium equations. The program passes the new edge set $E$ to both the equilibrium solver and the optimizer (Fig.~\ref{fig:exp-cases}(a)). The solver computes initial displacements. With $E$ fixed, the optimizer jointly determines nodal coordinates $X$, section areas $A$, and displacements $u$ subject to $K(X,A;E)u=f$. After optimizing geometry and sizing for each topology, the program rechecks candidates in ascending order of mass.

\paragraph{Isolating the fundamental mode through symmetry.}
G2-09 requires a first natural frequency no higher than $15.916$~Hz and a second frequency no lower than $28.648$~Hz. A doubly degenerate fundamental mode would give identical frequencies, making the bounds incompatible. The program exploits rotational and reflection symmetry to separate simple and paired modes. It considers each simple modal branch in turn for the fundamental mode and imposes the lower bound on the second frequency on all remaining modes. After optimizing shape and sections, it verifies the first two frequencies on the full dome (Fig.~\ref{fig:exp-cases}(b)).

\paragraph{Screening combinations of discrete section changes.}
In G2-13, increasing the section size of one group can offset the displacement increase caused by downsizing another. The program tests each group separately from a common baseline. It adds the resulting changes in displacement utilization to the baseline value to predict maximum utilization under combined changes. It screens combinations using this estimate, checks the full structure, and retains only feasible designs of lower cost (Fig.~\ref{fig:exp-cases}(c)).

\paragraph{Adding members based on relative displacement and preserving deck supports during removal.}
In G4-11, if violations persist after resizing, the program projects the relative displacement of each candidate member's endpoints onto its axis and divides by the member length. It prioritizes additions by the sum of squared ratios over load cases and checks clearances and angles. Once the design is feasible, it protects members that support the deck and uses axial force, length, and section size to select other members for removal or replacement. It verifies every change and updates the design only if its ranking improves (Fig.~\ref{fig:exp-cases}(d)).

Both G2-09 and G4-11 involve domes. In G2-09, frequency bounds guide the separation of modes. In G4-11, deformation and deck support requirements determine the order of member addition and removal. These programs illustrate how StructCraft translates distinct constraints into solution strategies and connects trial evaluations, candidate screening, and full verification through code blocks.

\subsection{Ablation of composable code blocks and branching exploration}
\label{sec:experiments-mechanism-ablation}

We tested four configurations on all 41 problems. Configuration A used the full StructCraft framework. In B, the model maintained a single program without composable code blocks and submitted the entire revised program at each round. In C, the model could revise only the current version, with no branching. Each of these three configurations received structural feedback and ran three times per problem. In D, the model generated 60 independent designs per problem directly from the specification without feedback. Figure~\ref{fig:exp-mech} includes all runs, with a score of zero when no feasible design was found.

\begin{figure}[htbp]
\centering
\includegraphics[width=\linewidth,height=.65\textheight,keepaspectratio]{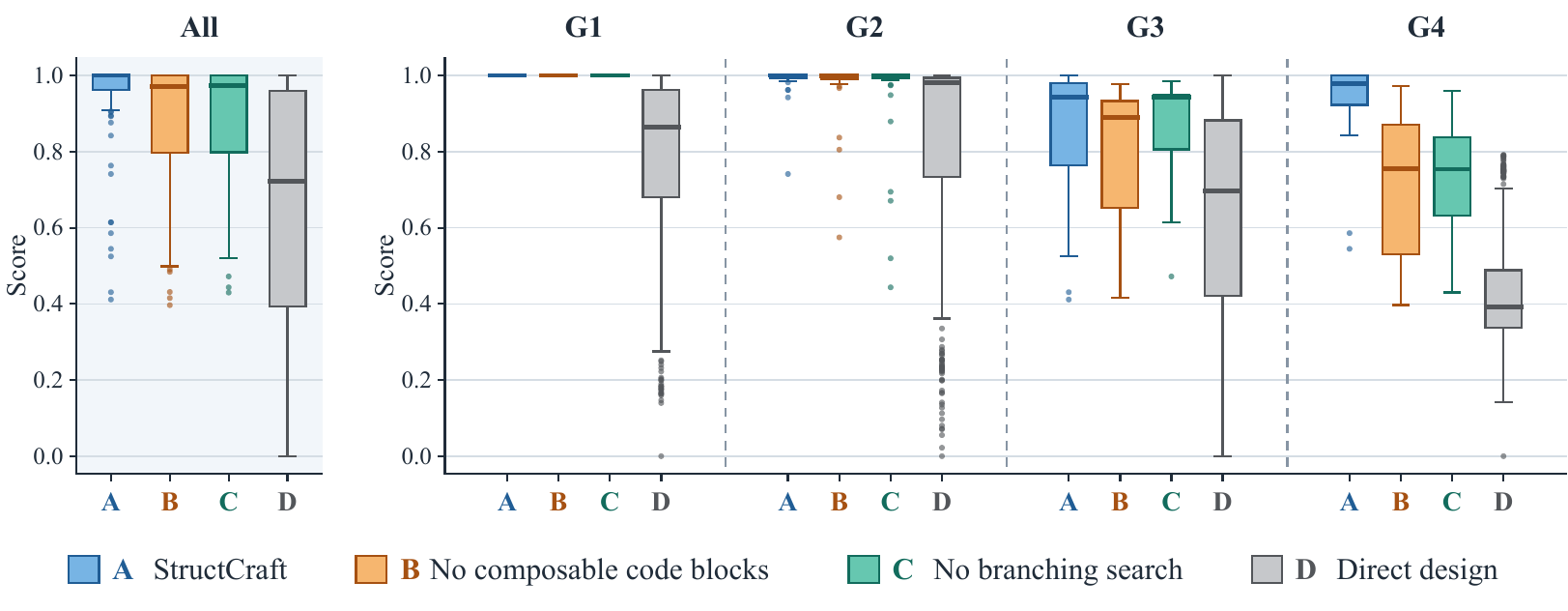}
\caption{Ablation study of composable code blocks and branching exploration.}\label{fig:exp-mech}
\end{figure}

Every run of the three iterative configurations yielded a feasible design, so differences in scores reflect differences in mass. The lower quartile was 0.963 for the full method and fell to 0.797 without composable code blocks and 0.798 without branching. Both mechanisms thus improved performance near the lower end of the score distribution.

The improvement was most consistent for the roof problems. On all 12, the median score over three runs was higher for the full method than for either ablation. For variable-topology trusses, the median scores with and without branching were nearly identical at 0.943 and 0.944, respectively.

The benefit of branching therefore varies even among tasks that permit topology changes. Roof designs must satisfy clearance, deck support, and mechanical constraints simultaneously. In G4-11, for example, different criteria govern member addition and removal. Composable code blocks let the model revise one criterion independently, and branching lets it compare revisions from the same layout. This may explain the consistent gains from both mechanisms on roofs.

\subsection{Performance across language models}
\label{sec:experiments-models}

To test whether the benefits of programmatic search generalize across models, we used DeepSeek V4.1 Flash, DeepSeek V4 Pro, and GLM-5.3. For each model and problem, we paired the score from one StructCraft run with the median score of 20 independent designs generated directly by that model (Fig.~\ref{fig:exp-models}).

\begin{figure}[htbp]
\centering
\includegraphics[width=\linewidth,height=.65\textheight,keepaspectratio]{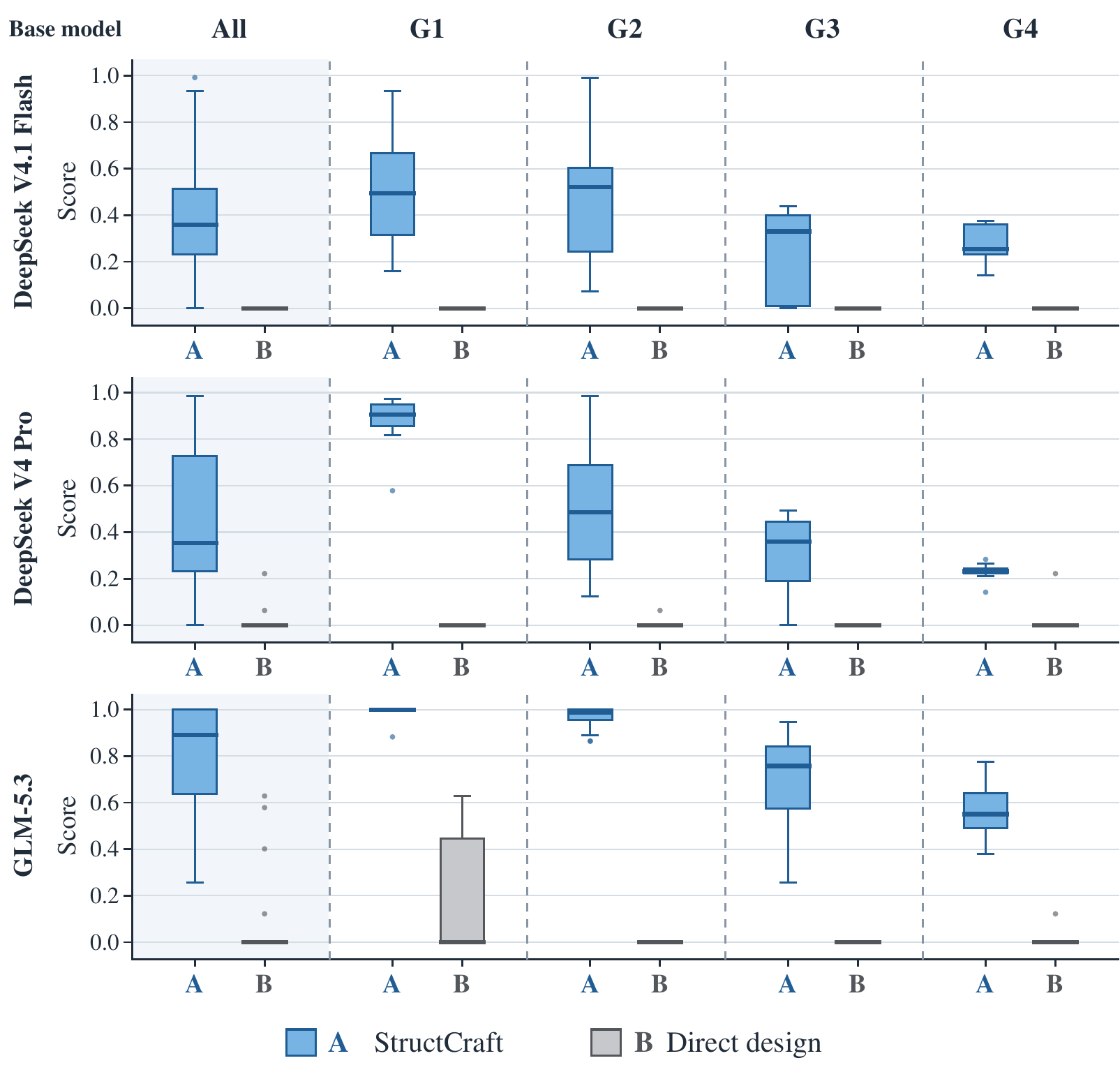}
\caption{Score distributions for StructCraft and direct design across base models.}\label{fig:exp-models}
\end{figure}

StructCraft improved scores in 119 of the 123 paired comparisons and tied in the remaining four. Each DeepSeek model improved on 39 problems, and GLM-5.3 improved on all 41.

For each model, the median problem-level score under direct design was zero. Thus, on at least 21 problems per model, more than half of the 20 attempts failed to produce a feasible design. With StructCraft, the respective medians rose to 0.359, 0.354, and 0.890. All three models benefited from programmatic search, although their final performance varied substantially.

\subsection{Effect of the outer-loop exploration budget}
\label{sec:experiments-settings}

Holding the evaluation allowance per round fixed, we ran each problem two, three, and two times with budgets of 10, 50, and 100 rounds, respectively. At each round, we recorded the score of the lightest design accepted so far, assigning zero if no feasible design had been found. Figure~\ref{fig:exp-length}(a) averages over all problems and runs for each budget. Figure~\ref{fig:exp-length}(b) first averages the three 50-round runs for each problem and then computes percentiles across problems.

\begin{figure}[htbp]
\centering
\includegraphics[width=\linewidth,height=.65\textheight,keepaspectratio]{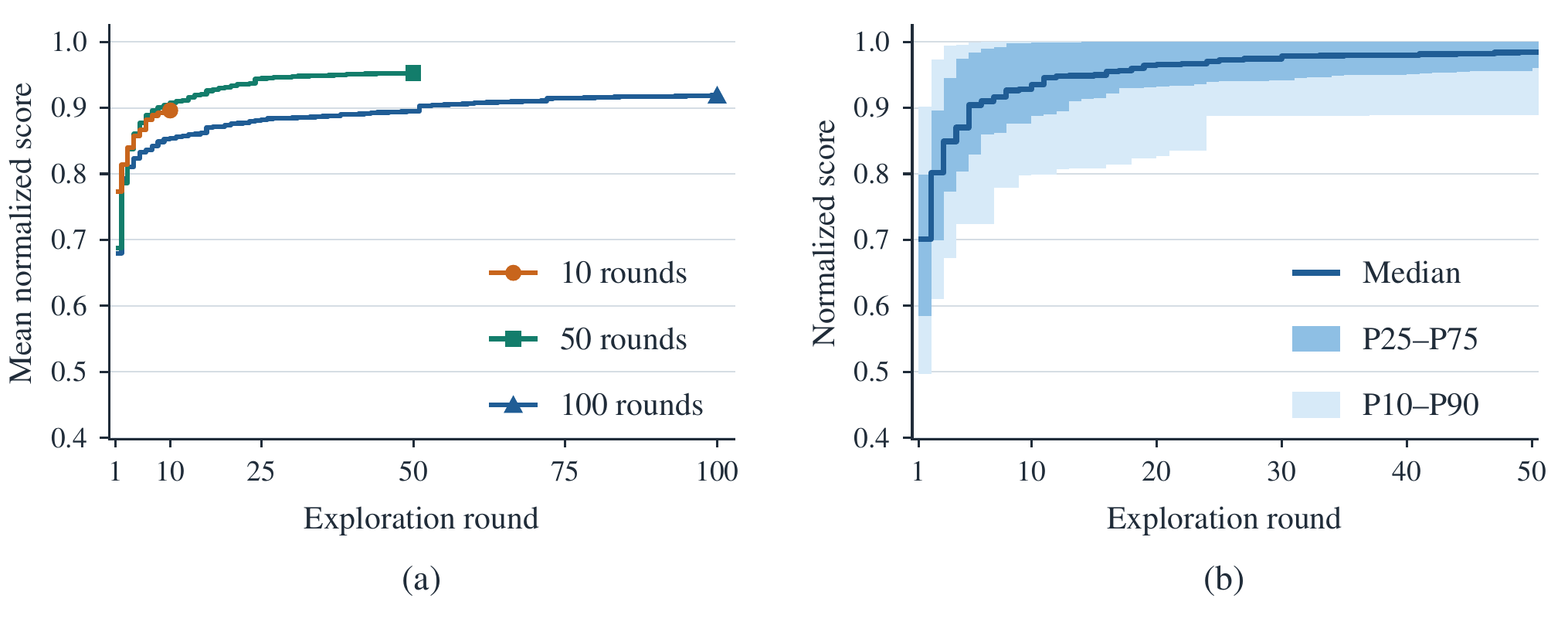}
\caption{Normalized scores during exploration. (a) Mean scores for different exploration budgets. (b) Distribution of mean scores across problems with a 50-round budget.}\label{fig:exp-length}
\end{figure}

Mean scores rose rapidly over the first 10 rounds at all three budgets, but the time required to reach high scores varied by problem. In the 50-round group, the 90th percentile was already close to 1 at round 10, whereas the 10th percentile was only 0.799. The latter rose to 0.889 by round 50, indicating substantial scope for improvement on some problems after the initial rapid gains.

At round 50, mean scores already differed between the 50- and 100-round groups (0.953 and 0.895, respectively). To separate the benefit of continued exploration from this between-group difference, we tracked subsequent progress within the same 100-round runs. The mean rose from 0.895 to 0.915 between rounds 50 and 75 and reached only 0.919 over the final 25 rounds. In 37 of 82 runs, the accepted design did not improve over the last 50 rounds.

A short budget may therefore end the search prematurely on some problems, while extending the budget uniformly yields diminishing average gains late in the search.

\subsection{Role of engineering feedback}
\label{sec:experiments-feedback-interface}

To examine which feedback helps the model achieve feasibility and reduce mass, we held the acceptance criteria fixed and compared full feedback (A) with variants that omitted detailed structural responses (B), explicit governing locations (C), or explicit numerical check results (D). A fifth variant (E) reported only violations. Figure~\ref{fig:exp-feedback} uses the highest of three scores per problem for A and one run per problem for each other configuration. We first compare the four variants with equal numbers of runs and then examine individual full-feedback runs on representative roofs.

\begin{figure}[htbp]
\centering
\includegraphics[width=\linewidth,height=.65\textheight,keepaspectratio]{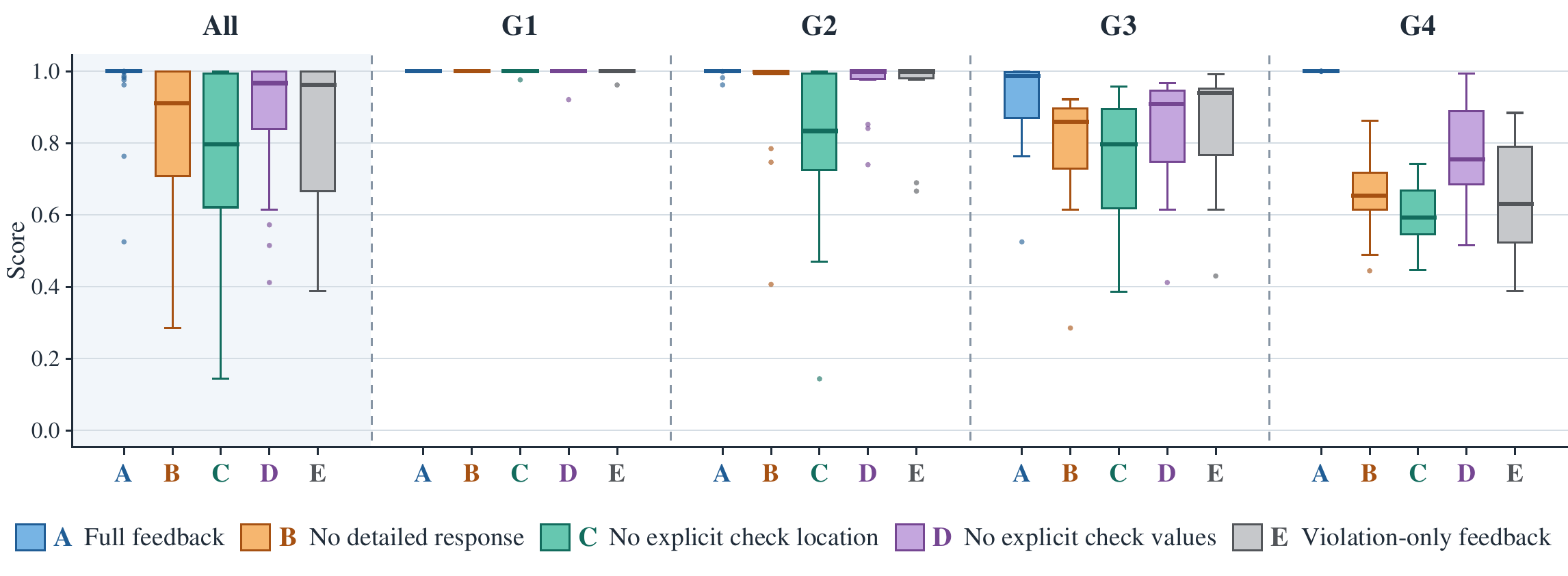}
\caption{Distributions of problem-level scores under different engineering feedback conditions.}\label{fig:exp-feedback}
\end{figure}

All five configurations produced feasible designs on all 41 problems. The main differences were in mass reduction. Among the four variants with reduced feedback, omitting governing locations gave the lowest median score (0.797). Omitting detailed responses yielded a median of 0.911. With violations alone, the median remained high at 0.962, but the lower quartile fell to 0.666. Violation reports alone thus sufficed to obtain lightweight designs on many problems, with considerable variation across problems.

With violations alone, the median score was close to 1 for fixed-connectivity trusses and about 0.6 for roofs. Scores were 0.396 for the shallow dome with central clearance (G4-03) and 0.388 for the roof with offset supports (G4-07). With full feedback, all three runs on each problem scored above 0.92.

A list of violations identifies problems to repair but becomes empty as soon as the design passes all checks. Governing locations can still identify members or nodes that limit further mass reduction. Margins help estimate how far sections can be downsized, and forces and displacements can guide changes in connectivity. In G4-11, for example, the program continued to use axial forces to select members for removal or replacement after reaching feasibility. The results and program examples suggest that detailed engineering feedback helps the model identify further opportunities to reduce mass after satisfying the constraints.
\clearpage

\endgroup

\section{Conclusions}
\label{sec:conclusion}

We introduced \emph{StructCraft}, a framework that enables an LLM to develop and iteratively refine design strategies for skeletal structures. An executable design graph represents operations such as node placement, member connectivity, and section sizing as composable code blocks. The model can revise individual blocks and recombine them across program versions. Engineering feedback guides branching exploration, helping the model compare changes and decide which rules to inherit or combine across branches.

StructCraft found feasible designs for all 41 benchmark problems, comprising 29 published benchmarks and 12 roof problems developed for this study. On 14 of the published benchmarks, its lightest feasible designs reduced mass by 2.2\% to 59.9\% relative to the lightest published design for each problem. Results on the remaining 15 were comparable to the published values. For roofs with no prescribed layout, StructCraft determined node positions, member connectivity, and section sizes from the support conditions and architectural requirements, producing novel connection patterns. In a retrospective evaluation of six problems from the 2021--2026 editions of the International Student Competition in Structural Optimization (ISCSO), StructCraft outperformed the published winning entry for each year.

In the ablation study, the benefits of composable code blocks and branching exploration were particularly pronounced for roof design. On every roof problem, the full method achieved a higher median score than either ablated configuration. Once a design was feasible, the model used several forms of engineering feedback, including structural responses, governing locations, and constraint margins, to identify members whose sections could be reduced further. Experiments with three base models showed that StructCraft can accommodate differences in their design capabilities.

The trusses, steel frames, and gridshells studied here all consist of discrete members, so the code blocks focus on node placement, member connectivity, and section sizing. Other structural systems may require different design operations and data dependencies. How well composable code blocks generalize to these systems remains an open question. All 41 benchmark problems call for minimizing structural mass subject to engineering constraints. The two bi-objective competition problems also examined the trade-off between structural mass and maximum nodal displacement. In practice, designers also weigh construction cost, embodied carbon, and ease of construction, and the relative importance of these factors varies by project. In engineering practice, the harness must translate project requirements and designer preferences into criteria for exploring, comparing, and accepting designs.

We plan to extend StructCraft to the design of shear walls, plates, and shells. By implementing wall layout, surface generation, and thickness assignment as composable code blocks, we will examine which parts of the design logic remain reusable after local changes and whether recombining blocks from different branches improves designs. To support comparisons across multiple objectives, we will adapt the evaluation and acceptance criteria in the harness to account for material availability, fabrication methods, and construction conditions on each project. The harness will retain feasible alternatives that offer different trade-offs among material use, construction cost, and embodied carbon, and will use structural engineers' feedback on these alternatives to guide further exploration.

\clearpage
\appendix
\section{Roof design benchmark}
\label{app:bench-shell}

The 12 problems in Table~\ref{tab:exp-shell-overview} minimize the total member mass $M=\sum_e \rho A_e L_e$, where $A_e$ and $L_e$ are the cross-sectional area and length of member $e$. Each problem specifies the roof boundary, support anchors, and pressure load cases. The designer determines the number and coordinates of unanchored nodes, the connectivity, and the section of each member. The steel has a Young's modulus of 200~GPa, a Poisson ratio of 0.3, and a density of $7850\,\mathrm{kg/m^3}$. The available circular hollow sections have outer diameter and wall thickness combinations of $88.9\times4$, $114.3\times5$, and $139.7\times5$~mm.

\paragraph{Geometric design domain.}
Table~\ref{tab:app-shell-limits} gives the overall plan dimensions $L_x,L_y$, the numbers of reference grid divisions $n_x,n_y$, and the nominal layer spacing $d$. With $u=2x/L_x-1$ and $v=2y/L_y-1$, the reference elevation is
\[
 h(x,y)=h_0+a(1-u^2)+b(1-v^2)+cuv+r(1-|u|).
\]
Nodes must lie within the roof footprint. The vertical offset $z-h$ must fall within $[-0.12,0.12]$~m for the upper chord and $[-1.45d,-0.55d]$~m for the lower chord. Let $\Delta x=L_x/n_x$ and $\Delta y=L_y/n_y$. For each required layer, the nearest node to the center of each active cell must be within a horizontal distance of $0.8\sqrt{\Delta x^2+\Delta y^2}$. All problems except G4-10 and G4-12 require coverage in both layers. The reference grid imposes no restrictions on the final topology.

In Table~\ref{tab:app-shell-limits}, $S$ denotes the support arrangement and $s$ the deck span direction. The upper limits on deck span, member length, absolute vertical displacement, and Euler buckling utilization ratio are $\ell$, $L$, $w$, and $\eta$, respectively. Displacements are in mm and all other lengths in m.

\begin{table}[htbp]
\centering
\caption{Geometric parameters and design limits for the roof structures.}
\label{tab:app-shell-limits}
\renewcommand{\baselinestretch}{1}\scriptsize
\setlength{\tabcolsep}{1pt}\renewcommand{\arraystretch}{1.12}
\begin{tabular*}{\linewidth}{@{\extracolsep{\fill}}lccrc ccrrrr@{}}
\toprule
ID & $L_x{\times}L_y$ & $n_x{\times}n_y$ & $d$ & $(h_0,a,b,c,r)$ & $S$ & $s$ & $\ell$ & $L$ & $w$ & $\eta$\\
\midrule
G4-01 & $8\times 6$ & $4\times 3$ & 0.80 & $(3,0.65,0,0,0)$ & A & x & 2.240 & 3.410 & 30 & 0.90 \\
G4-02 & $10\times 8$ & $5\times 4$ & 1.00 & $(3,0,0,0,0)$ & A & x & 2.240 & 3.480 & 35 & 0.90 \\
G4-03 & $12\times 9$ & $6\times 4$ & 1.15 & $(4,1,0.8,0,0)$ & A & y & 2.520 & 3.950 & 45 & 0.90 \\
G4-04 & $12\times 10$ & $6\times 5$ & 1.10 & $(4,0,0,1.25,0)$ & A & y & 2.240 & 3.520 & 50 & 0.90 \\
G4-05 & $12\times 10$ & $6\times 5$ & 1.30 & $(4,0.6,0.55,0,0)$ & A & y & 2.240 & 3.611 & 50 & 0.90 \\
G4-06 & $12\times 10$ & $6\times 5$ & 1.25 & $(4,0.6,0.55,0,0)$ & A & x & 2.240 & 3.587 & 50 & 0.90 \\
G4-07 & $12\times 12$ & $6\times 6$ & 1.40 & $(4,0.9,0.55,0,0)$ & B & x & 2.240 & 3.661 & 55 & 0.90 \\
G4-08 & $12\times 15$ & $6\times 5$ & 1.20 & $(4,0,0.35,0,1.45)$ & A & y & 3.360 & 4.408 & 55 & 0.75 \\
G4-09 & $6\times 3$ & $3\times 2$ & 0.80 & $(3,0,0,0,0)$ & C & y & 1.680 & 3.045 & 35 & 0.80 \\
G4-10 & $10\times 8$ & $4\times 4$ & 1.00 & $(4,1.45,0.75,0,0)$ & A & x & 2.800 & 3.891 & 120 & 0.90 \\
G4-11 & $12\times 12$ & $6\times 6$ & 1.40 & $(4.3,0.9,0.9,0,0)$ & D & x & 2.240 & 4.350 & 45 & 0.90 \\
G4-12 & $10\times 10$ & $5\times 6$ & 0 & $(4.3,0.85,0.85,0,0)$ & D & x & 2.240 & 3.650 & 120 & 0.90 \\
\bottomrule
\end{tabular*}
\end{table}

\paragraph{Geometric and mechanical constraints.}
Each design may contain at most $2(n_x+1)(n_y+1)+40$ nodes and 1000 members. Isolated nodes are prohibited. Both nodes and member segments must remain outside the exclusion volumes. Each member must be at least 0.35~m long, and the angle between any two members at a joint must be at least $10^\circ$.

G4-10 and G4-12 use three-dimensional elastic beam elements in OpenSees. The other problems use pin-jointed spatial truss elements implemented in NumPy. Under each load case, the design must satisfy the displacement and buckling limits in Table~\ref{tab:app-shell-limits} and the axial stress limit $|N_e|/A_e\le150\,\mathrm{MPa}$. For a compressive force of magnitude $N_e^-$, the Euler buckling utilization is
\[
    \frac{N_e^- L_e^2}{\pi^2 E I_{\min,e}} .
\] For beams, the larger compressive end force governs. The beam model accounts for flexural deformation without imposing a separate bending stress limit.

\paragraph{Support conditions.}
The letters $XYZ$, $YZ$, and $Z$ identify restrained translations. Rotations at beam nodes are free. Arrangement A restrains $XYZ$, $YZ$, $Z$, and $Z$ at $(0,0)$, $(L_x,0)$, $(0,L_y)$, and $(L_x,L_y)$, respectively. Arrangement B retains these restraints and moves the second and third supports to $(12,2)$ and $(0,10)$. Arrangement C restrains all translations at the four points at the cantilever root with $x=0$, $y\in\{0,3\}$, and $z\in\{2.2,3.0\}$. In all other arrangements, the support elevation is $h(x,y)$.

Arrangement D uses a polygonal boundary inscribed in a circle. Let $B=L_x=L_y$ and $v_j=0.88(2j/n_y-1)$. The reference grid in plan is
\[
 \Phi(i,j)=\frac{B}{2}\left(1+(2i/n_x-1)\sqrt{1-v_j^2},\,1+v_j\right).
\]
The boundary joins successive left endpoints and successive right endpoints of rows $j=0,\ldots,n_y$ and closes across the first and last rows. Cell centers are at $\Phi(i+1/2,j+1/2)$. Supports lie at both ends of rows $j=1,3,5$. The left and right supports of row 1 restrain $XYZ$ and $YZ$, respectively. The other four restrain only $Z$.

In Table~\ref{tab:app-shell-loads}, $p_0$ and $p_1$ denote the pressures (Pa) applied to the entire roof and to a local region, respectively. Coordinates for the loaded regions and exclusion volumes are in meters. Each ellipsoid is defined by its center and three semi-axis lengths, and each box by two opposite corners.

\begin{table}[htbp]
\centering
\caption{Roof loads and local boundary conditions.}
\label{tab:app-shell-loads}
\renewcommand{\baselinestretch}{1}\scriptsize
\setlength{\tabcolsep}{2pt}\renewcommand{\arraystretch}{1.12}
\begin{tabular*}{\linewidth}{@{\extracolsep{\fill}}lrrll@{}}
\toprule
ID & $p_0$ & $p_1$ & Loaded region $[x_0,x_1]\times[y_0,y_1]$ & Exclusions or special conditions\\
\midrule
G4-01 & 500 & 750 & $[0,4]\times [0,6]$ & Ellipsoid $(4,3,2.34)$, $(1.4,1.2,0.43)$ \\
G4-02 & 500 & 1150 & $[1.4,5.7]\times [1.52,5.84]$ & No exclusion zone \\
G4-03 & 500 & 750 & $[0,6]\times [0,9]$ & Box $(4.1,2.7,2.1)$, $(7.9,6.3,4.25)$ \\
G4-04 & 500 & 750 & $[0,12]\times [0,5]$ & Separate eccentric loads \\
 &  & 800 & $[6.48,12]\times [0,10]$ &  \\
G4-05 & 500 & 750 & $[0,6]\times [0,10]$ & Courtyard $[4,8]\times[4,6]$ \\
G4-06 & 500 & 750 & $[0,12]\times [0,5]$ & Notch and passage (see text) \\
G4-07 & 500 & 750 & $[0,6]\times [0,12]$ & Ellipsoid $(7.7,5,2.96)$, $(2.4,1.4,0.7)$ \\
G4-08 & 2000 & 3000 & $[0,6]\times [0,15]$ & Ridge at $x=6$ \\
G4-09 & 500 & 750 & $[3,6]\times [0,3]$ & Free end at $x=6$ \\
G4-10 & 500 & 850 & $[1,6.2]\times [1.76,6.16]$ & Optional lower chord \\
G4-11 & 500 & 750 & $[0,6]\times [0,12]$ & Ellipsoid $(6,6,3.35)$, $(2.2,2.2,0.85)$ \\
G4-12 & 500 & 900 & $[3.7,9.2]\times [2.2,7.8]$ & Upper chord only \\
\bottomrule
\end{tabular*}
\end{table}

\paragraph{Loads and load transfer.}
The pressure cases in Table~\ref{tab:app-shell-loads} act independently. Each includes member self-weight per unit length $\rho A_e g$, with $g=9.80665\,\mathrm{m/s^2}$. Pressure acts vertically downward. Its resultant equals the pressure multiplied by the area where the loaded region overlaps the effective roof footprint. The courtyard in G4-05 and the notch $[8,12]\times[4,8]$ in G4-06 interrupt the deck strips and exclude those areas from the pressure load. G4-06 also requires a clear passage within the box defined by $(2.15,1.1,2.15)$ and $(5.9,3.1,3.05)$. Roof loads remain in place above all clearance zones of finite height.

The deck spans in one direction. Upper-chord members crossing each strip provide support. Both ends of every strip segment, including those at openings, require support, and the projected spacing between consecutive supports must not exceed $\ell$. The integration intervals across the strips are delimited by endpoints and intersections of support lines, roof boundaries, and loading boundaries. Each interval uses three-point Gaussian quadrature. At a quadrature point with width weight $\omega$, let $s_L$ and $s_R$ denote adjacent support coordinates. If the loaded portion of the span has length $b_p$ and centroid $\bar s$, equilibrium of the simply supported strip gives the reactions
\[
 P=p\,b_p\omega,\qquad
 R_L=P\frac{s_R-\bar s}{s_R-s_L},\qquad R_R=P-R_L .
\]
For a pin-jointed member, a reaction $R$ at relative position $\lambda$ contributes nodal loads $(1-\lambda)R$ and $\lambda R$. Each end also carries half the member weight. The spatial beam model retains the actual points of application of deck reactions and distributes self-weight along each member. Every change to the upper chord therefore requires a new determination of deck spans and load distribution.
\clearpage

\section{Lightest feasible designs by problem group}
\label{app:best-designs}

\begin{figure}[htbp]
    \centering
    \includegraphics[width=\linewidth,height=.68\textheight,keepaspectratio]{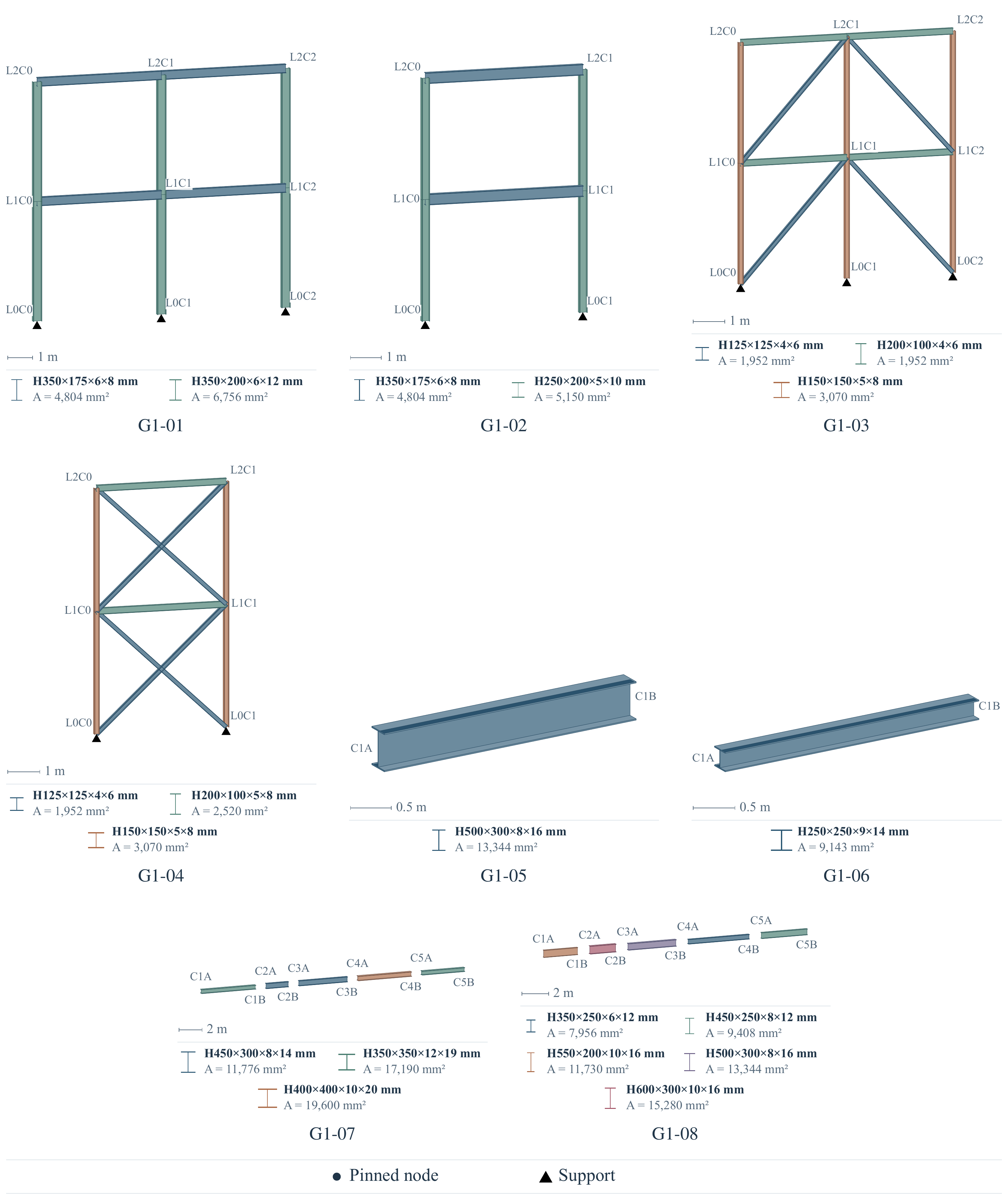}
    \caption{Lightest feasible designs for steel frames and members (G1).}
    \label{fig:best-g1}
\end{figure}

\begin{figure}[p]
    \centering
    \includegraphics[width=\linewidth,height=.90\textheight,keepaspectratio]{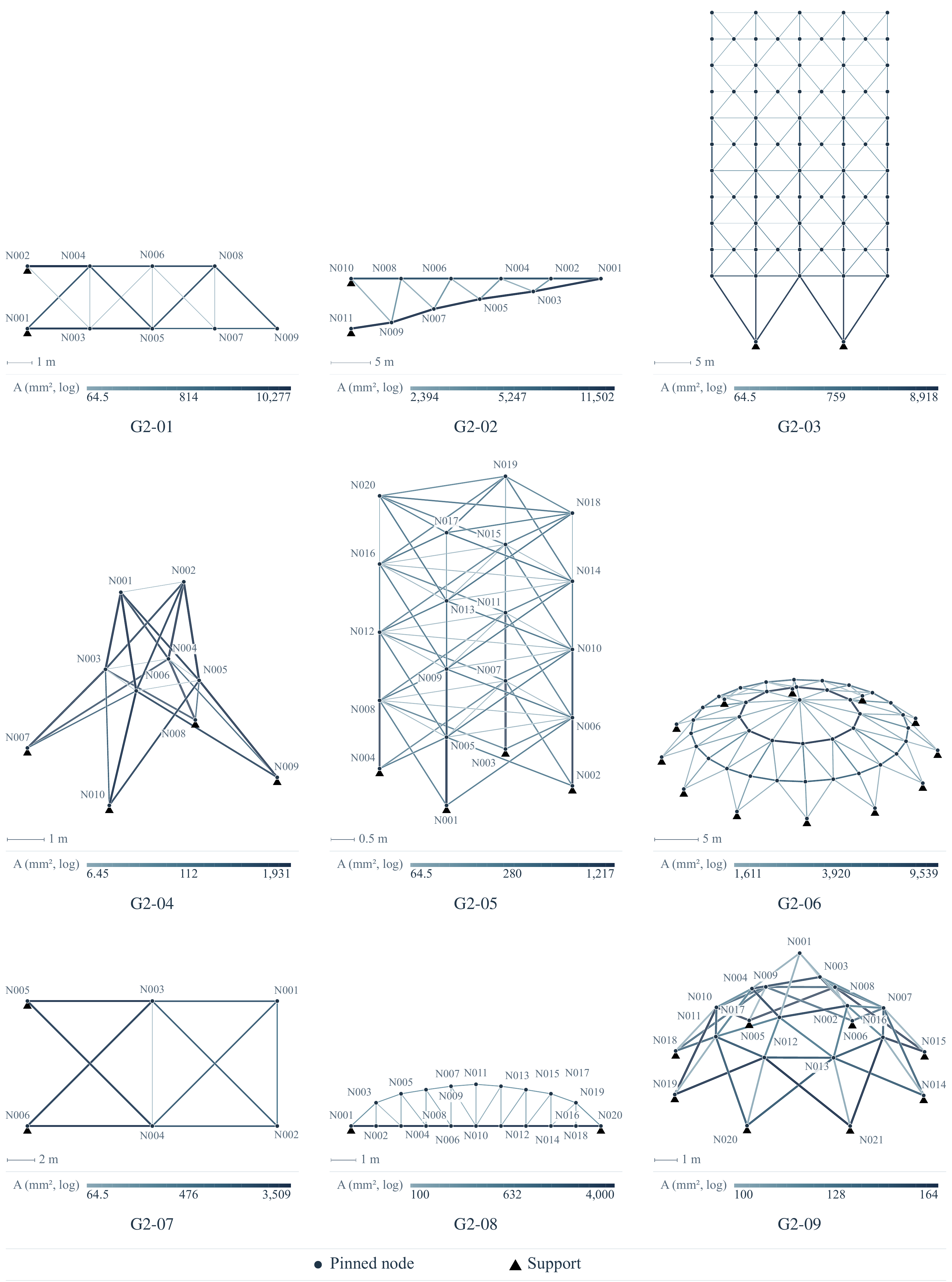}
    \caption{Lightest feasible truss designs with continuous section sizes (G2).}
    \label{fig:best-g2}
\end{figure}

\begin{figure}[p]
    \centering
    \includegraphics[width=\linewidth,height=.90\textheight,keepaspectratio]{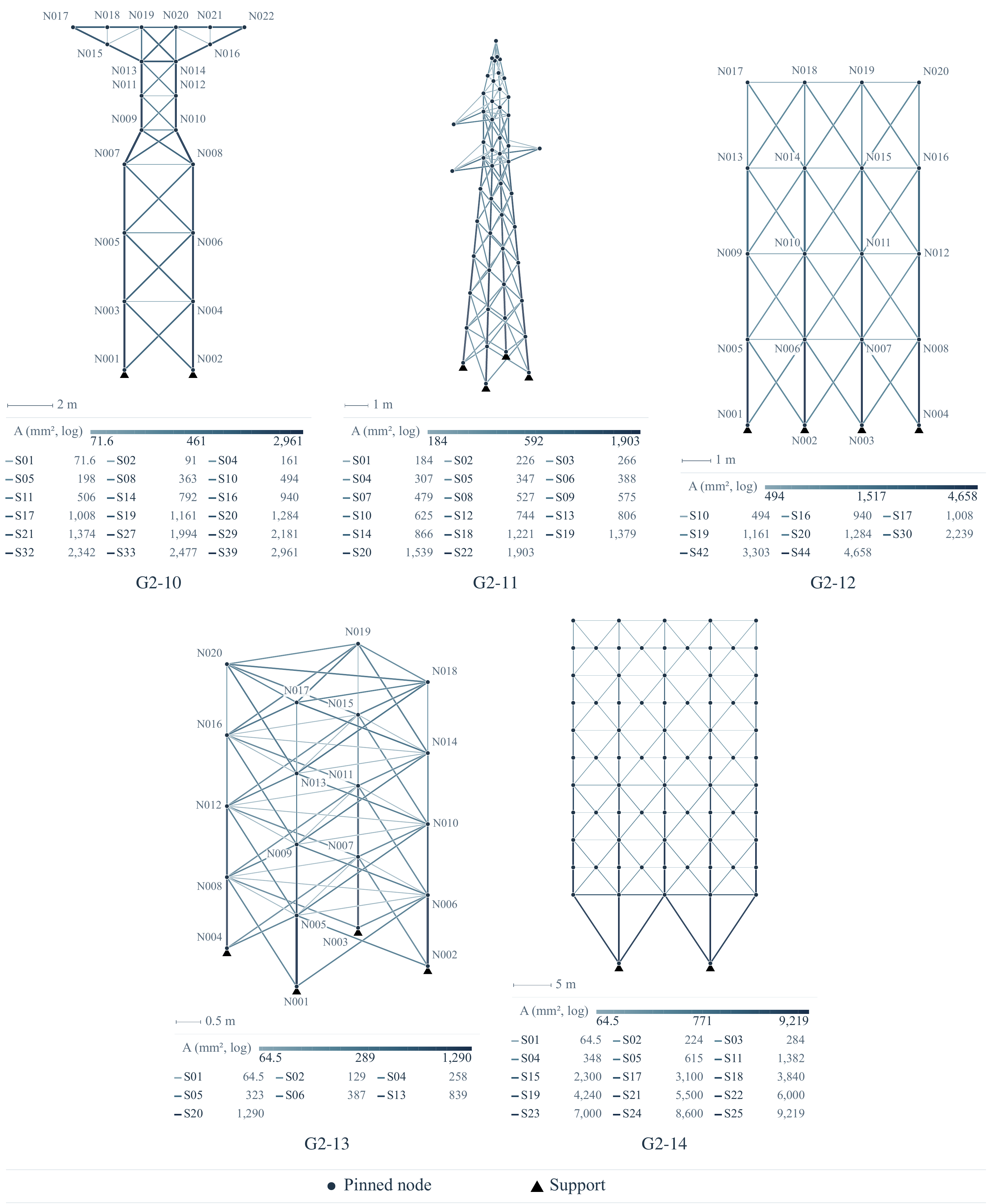}
    \caption{Lightest feasible truss designs with discrete sections (G2).}
    \label{fig:best-g2-discrete}
\end{figure}

\begin{figure}[p]
    \centering
    \includegraphics[width=\linewidth,height=.90\textheight,keepaspectratio]{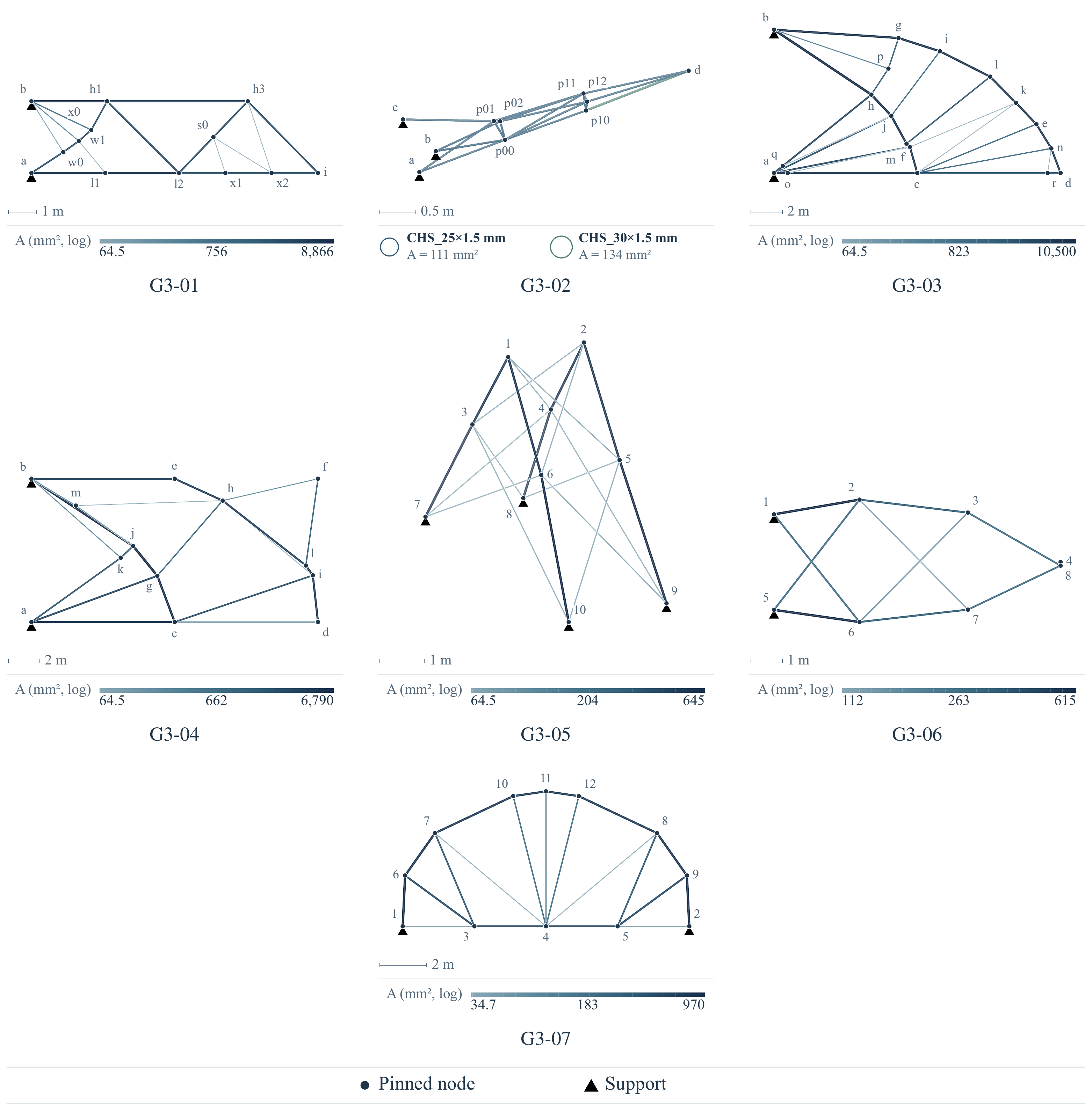}
    \caption{Lightest feasible designs for trusses with variable topology (G3).}
    \label{fig:best-g3}
\end{figure}

\begin{figure}[p]
    \centering
    \includegraphics[width=\linewidth,height=.90\textheight,keepaspectratio]{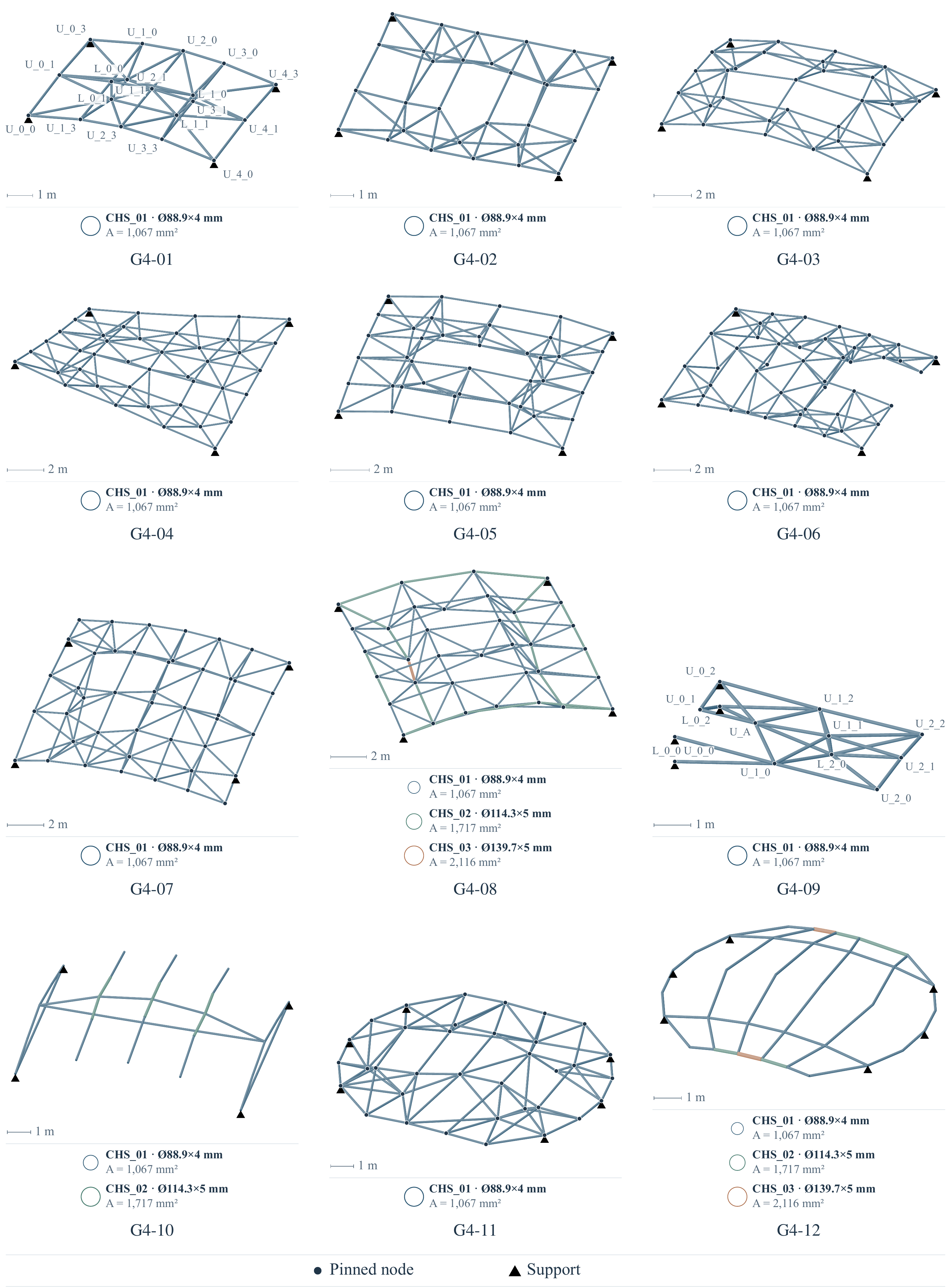}
    \caption{Lightest feasible designs for the roof structures (G4).}
    \label{fig:best-g4}
\end{figure}

Figures~\ref{fig:best-g1}--\ref{fig:best-g4} show the lightest feasible design that StructCraft found for each problem across all configurations. Panel identifiers correspond to the results tables in the main text. Each panel has its own scale, and \(A\) denotes the cross-sectional area of a member.

\clearpage
\section{Lightest feasible designs for the ISCSO problems}
\label{app:iscso-designs}

\begin{figure}[!ht]
    \centering
    \includegraphics[width=\linewidth,height=.81\textheight,keepaspectratio]{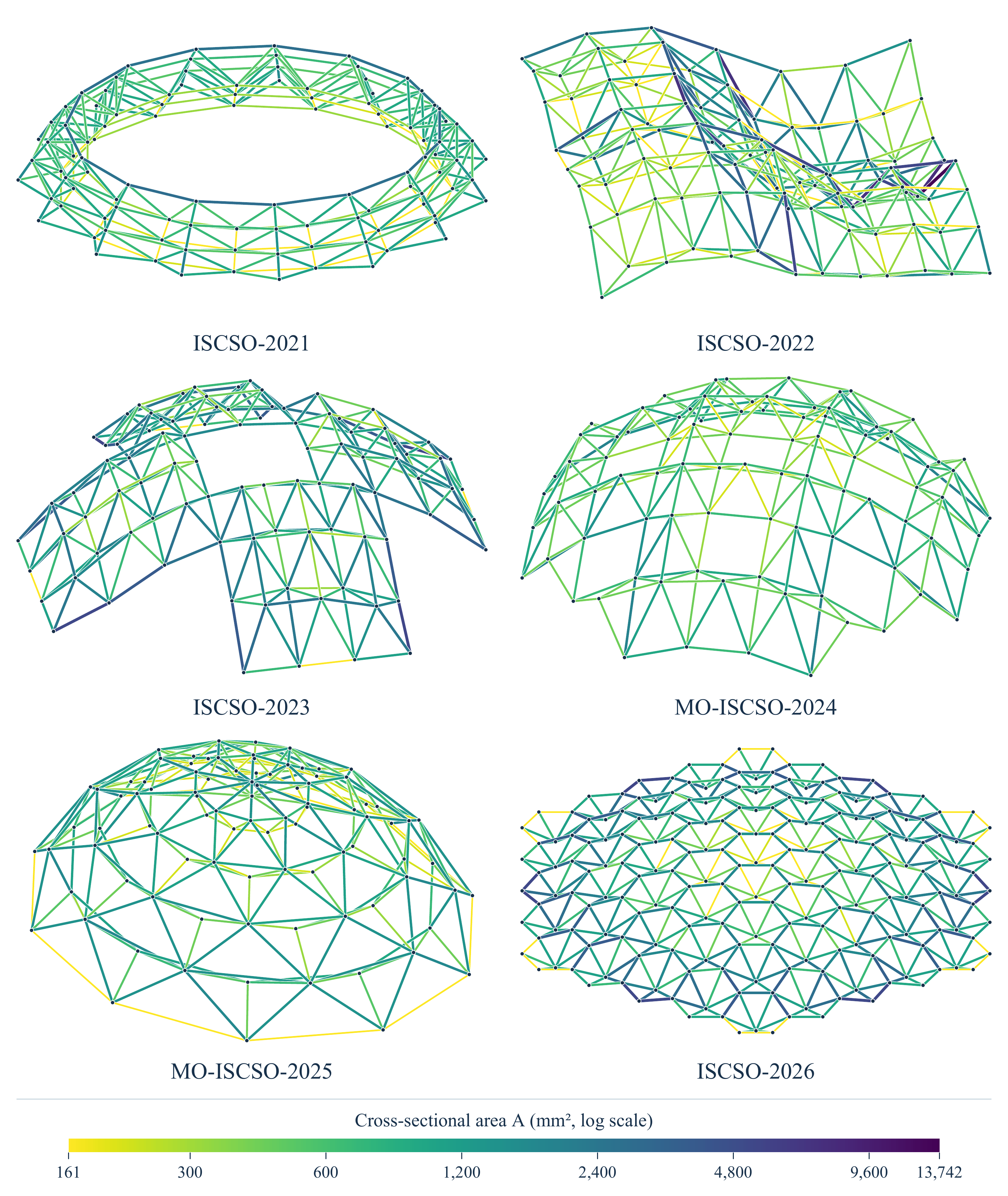}
    \caption{Lightest feasible designs found by StructCraft for the 2021--2026 ISCSO problems. For 2024 and 2025, the design shown is the lightest on the computed Pareto front for that year. Color and line width indicate member cross-sectional area~\(A\).}
    \label{fig:best-iscso}
\end{figure}
\clearpage

\FloatBarrier
\begingroup
\raggedright

\endgroup

\end{document}